\documentclass[journal]{IEEEtran}

\usepackage[T1]{fontenc}
\usepackage{amsmath,amssymb,amsthm,bm}
\usepackage{placeins}
\usepackage{mathrsfs}
\usepackage{cite}
\usepackage{tabularx}
\usepackage{array}
\usepackage{graphicx}
\usepackage{xcolor}
\definecolor{revisionorange}{RGB}{0,0,0}
\usepackage{stfloats}
\usepackage{algorithm}
\usepackage{algpseudocode}
\usepackage{comment}
\usepackage{array}
\makeatletter
\def\@IEEEfigurecaptionsepspace{\vspace*{-1.3\baselineskip}}
\def\@IEEENORMtitlevspace{1.1\baselineskip}
\def\@IEEEMINtitlevspace{0.8\baselineskip}
\makeatother

\newcommand{\algstrong}[1]{\textbf{#1}}

\algrenewcommand\algorithmicrequire{\algstrong{Require:}}
\algrenewcommand\algorithmicensure{\algstrong{Ensure:}}
\algrenewcommand\algorithmicfor{\algstrong{for}}
\algrenewcommand\algorithmicforall{\algstrong{for all}}
\algrenewcommand\algorithmicdo{\algstrong{do}}
\algrenewcommand\algorithmicif{\algstrong{if}}
\algrenewcommand\algorithmicthen{\algstrong{then}}
\algrenewcommand\algorithmicelse{\algstrong{else}}
\algrenewcommand\algorithmicend{\algstrong{end}}
\algrenewcommand\algorithmicreturn{\algstrong{return}}
\floatname{algorithm}{\algstrong{Algorithm}}

\newtheorem{proposition}{Proposition}

\newtheorem{theorem}{Theorem}
\newtheorem{corollary}{Corollary}

\DeclareMathOperator{\real}{Re}
\DeclareMathOperator{\imag}{Im}

\newcommand{\abs}[1]{\left\lvert #1 \right\rvert}

\newcommand{\Hh}{^{\mathrm H}}
\newcommand{\wY}[1]{%
  \smash[t]{\widetilde{\bm{\mathcal{Y}}}}%
  \vphantom{\bm{\mathcal{Y}}}_{#1}^{w}%
}
\begin{document}

\title{Constructing Stability-Constrained Operating Regions of Power Electronics-Dominated Power Systems via Geometric DW Shell
Separation}

\author{Zhixian Hou, Linbin Huang, Ruohan Leng, Liangxiao Luo, and Huanhai Xin

\thanks{This work was supported by the Smart Grid National Science and Technology Major Project of China under Grant 2026ZD0812903. }
\thanks{The authors are with the College of Electrical Engineering, Zhejiang University, Hangzhou 310027, China. (E-mail: {houzx, hlinbin, lengruohan, luolx, xinhh}@zju.edu.cn).}
}
%

\maketitle

\begin{abstract}
\bfseries
Small-signal stability of power electronics-dominated power systems strongly depends on operating conditions due to nonlinear converter
dynamics and network interactions. Hence, stability assessment at isolated
operating points is insufficient to characterize the stable
operating region. This paper presents a geometric framework to effectively
construct stability-constrained operating regions (SCORs) based on
Davis--Wielandt shell separation. Our approach uses a Bloch sphere parameterization
to provide an exact representation of each converter DW shell,
allowing the multi-converter separation margin to be evaluated without
extensive sampling or explicit construction of the aggregate convex
hull. The separation margin, together with power-flow and voltage
constraints, determines the admissible stable operating region. To
avoid exhaustive evaluation in the high-dimensional operating space,
local information of converter--network interaction is used to generate candidate boundary
points, which are verified through accurate margin evaluation. 
Case studies show that the proposed method
constructs SCORs certified by the DW shell
separation condition, which is much faster and more efficient than eigenvalue-based SCOR construction. Moreover, it identifies key changes in
the critical converter-network interaction as operating conditions vary. 
\end{abstract}

\begin{IEEEkeywords}
\bfseries
Davis--Wielandt shell, operating points, small-signal stability, stability-constrained operating regions.
\end{IEEEkeywords}

\section{Introduction}
{
\IEEEPARstart{T}{he} increasing penetration of power electronics (PE) is changing
the dynamic behavior of power systems. In addition to
conventional electromechanical dynamics, converter control loops and their
coupling through the network have gained prominence in stability assessment.
Small-signal stability can vary appreciably with control gains, line dynamics,
and in particular, operating conditions due to the nonlinear dynamics in the system
{\cite{kravis2024inverter,shah2019largesignal,zou2020twovar,zhang2021annimpedance,qiu2022blackbox,gong2019synchronization}}.
For instance, variations in wind speed and photovoltaic output change converter power
injections and the power flow, which further causes changes in the operating condition as well as the converter admittances and the
interactions among converters through the network
{\cite{shah2019largesignal,zou2020twovar,zhang2021annimpedance,qiu2022blackbox}}. These characteristics of PE-dominated
power systems make the construction of a stability-constrained operating region
(SCOR) necessary but challenging.

The SCOR problem is related to, but distinct from, established operating region
analysis. Operating regions in steady-state studies are determined by the
power-flow equations together with operating and engineering limits.
Feasible-space calculation, inner approximations, and feasible-path methods
have been used to identify these regions
{\cite{molzahn2017opfspaces,nguyen2019inner,lee2020feasiblepath}}. Dynamic
security region methods instead characterize pre-disturbance operating
conditions from which a system remains stable after a specified disturbance.
Their boundaries are obtained from energy functions, stable manifolds,
time-domain simulation, or hybrid physical and data-based models
{\cite{zeng2002pdsr,xue2006dsr,makarov2009widearea,lee2015sor,ren2025pdsr}}. These boundaries are governed by steady-state feasibility,
operating limits, or the post-fault response. They do not represent the
operating boundary imposed by small-signal stability in PE-dominated power
systems.

Several studies have accounted for the dependence of converter stability on operating
conditions. For instance, state-space linearizations, impedance models, and
data-driven identification methods have been used to characterize stability
over a range of operating conditions {\cite{zhang2024dnn}}. In particular,
eigenvalue and modal analyses have constructed stability regions for doubly
fed induction generators in the complex power-injection plane
{\cite{qin2013sssr,du2023allspeed}}. Variable-operating-condition impedance models, reduced input--output
descriptions, and fitted boundaries have characterized stability regions for
individual voltage source converters or homogeneous converter groups
{\cite{liu2023vopim,xie2025sor,xie2023fullspace,wang2024sssr}}. These existing methods
clarify how operating conditions and control parameters affect stability, but
their region descriptions commonly rely on a particular converter class,
equivalent subsystem, or homogeneous network structure.

The analysis becomes highly complex when considering heterogeneous converters connected through a power network. A change in the power
injection at one converter updates the power-flow solution, terminal voltages,
and phase angles, and may alter the dynamic interactions among all the
converters. Many existing studies simplify this dependence by a restricted set
of operating variables: measures of grid strength relate the stability limit
to selected operating quantities {\cite{liu2024goscr}}; security regions for
subsynchronous interactions are often constructed in a reduced
power-injection space {\cite{zhan2024injection}}; probabilistic methods
characterize the effect of renewable uncertainty on small-signal stability
{\cite{liu2016pvprob,xiao2026tgmm,benedetti2026pssa}}, whereas sensitivity
analysis identifies the locations most affected by an operating change
{\cite{liu2025vulnerable}}. However, exact and accurate SCORs can hardly be obtained.

Frequency-domain geometric criteria offer a complementary route to stability
certification. For instance, Nyquist and gain--phase conditions relate closed-loop stability
to the relative location of frequency-response curves or sets
{\cite{huang2024gainphase,baron2025mixed}}, where the matrix phase theory establishes
a basis for phase-based set descriptions {\cite{wang2020phases}}. Numerical
ranges, scaled relative graphs (SRGs), \(x\)-\(z\) graphs, and
Davis--Wielandt (DW) shells further extend this viewpoint to reduce the conservatism
{\cite{baron2025decentralized,baron2027impact,huang2025projecting,zhang2025phantom}}. Such
criteria can evaluate structured converter and network models without forming
a high-dimensional closed-loop state matrix, which has the potential of analyzing large-scale systems with heterogeneous converters. However, it still remains challenging and unclear how these new approaches can handle the high-dimensional operating space and construct SCORs. The main difficulty lies in the fact that all the converters can be strongly coupled through the power network, and thus individual converter
limits cannot characterize the system-level stability boundary. 

To this end, this paper develops a geometric method for constructing the SCOR of
PE-dominated power systems with heterogeneous converters. DW shell separation is used to characterize
the stability boundary in the high-dimensional operating space,
and an efficient numerical algorithm is developed for the SCOR construction.
The obtained SCOR provides a direct description of the admissible operating
range and offers practical guidance for system operation and power dispatch.
The main contributions are summarized as follows.

\begin{enumerate}
    \item  An exact Bloch sphere parameterization is used to describe the DW shells of
heterogeneous converters. It effectively retains converters' dynamics under
different operating conditions with minimum DW shell sampling.
    \item  A DW shell separation margin is proposed, which uses individual converter
DW shell and network eigenmodes. Such a margin is used to find stable operating points, and its computation is scalable as the number of
converters increases. Moreover, it enables locating the critical converters that undermine stability. 

    \item  An efficient algorithm is developed for SCOR boundary construction in the
high-dimensional operating space, where critical converter-network interaction information is used
to guide the boundary tracing, avoiding extensive
evaluation of the entire operating space.

\end{enumerate}

The remainder of this paper is organized as follows. Section~\ref{sec:geometric_prelim_new} presents
the system modeling under varying operating conditions and
establishes the DW shell separation condition. Section~III formulates the
DW shell separation margin and develops the efficient algorithm for SCOR
boundary construction. Section~IV evaluates the proposed method through two
case studies, and Section~V concludes the paper.
}

\section{Operating-Condition-Dependent Feedback Model and DW Shell Separation}
\label{sec:geometric_prelim_new}

This section derives the closed-loop model of the PE-dominated system taking into account the operating conditions. We then establish a stability condition for this feedback system based on DW shell separation
and introduce a weighting method that 
accounts for the converter-network coupling effects. This weighting method provides a 
basis for defining the system stability margin through DW shell separation.

\begin{figure}[!t]
    \centering
    \includegraphics[width=0.95\columnwidth]{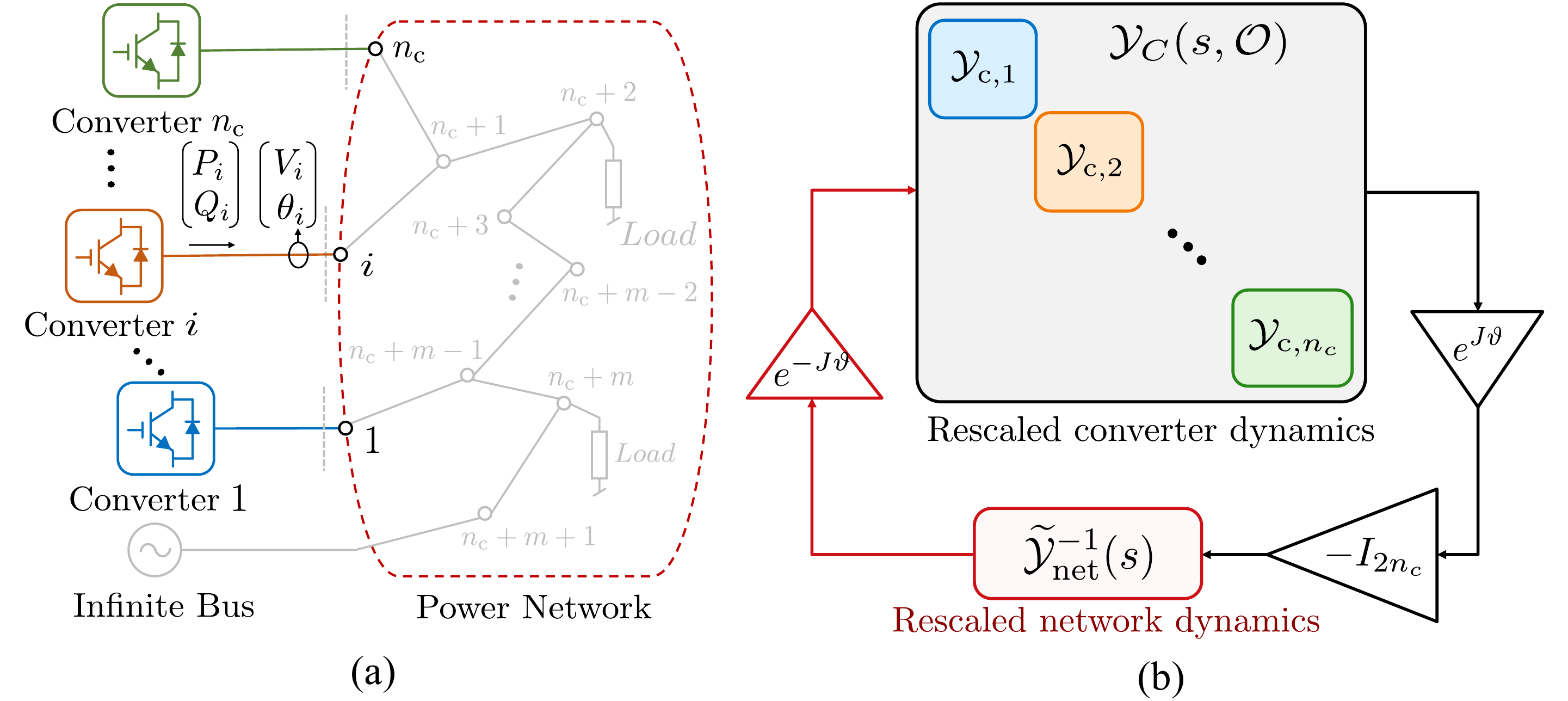}
    \vspace{1.0\baselineskip}
    \caption{Modeling framework for a PE-dominated power system: (a) schematic
    of the system and (b) Equivalent negative-feedback interconnection of the rescaled converter and network models.}
    \label{fig:system_model}
\end{figure}

\subsection{Closed-Loop Modeling of PE-Dominated Power Systems}

Consider a typical PE-dominated power system, as illustrated in
Fig.~\ref{fig:system_model}(a), where $n_c$ converters are interconnected
through the power network. All converters employ PQ control and may
operate at different steady-state operating points. The operating point
of the $i$-th converter is characterized by
$O_i=[P_i,Q_i,V_i]^{\top}$, where $(\cdot)^{\top}$ denotes the transpose of a vector or matrix, $P_i$ and $Q_i$ are the active and reactive power, and the voltage $V_i$ is determined by the power-flow
solution. 
The admissible operating region of the $i$-th converter is 
\begin{equation}
\mathcal{A}_i:=
\left\{
O_i:P_i^2+Q_i^2\leq\mathcal{S}_i^2,\,
\phi_i\in\Theta_i,\,
V_i\in\mathcal{V}_i
\right\}.
\end{equation}
where $\phi_i:=\angle(P_i+\mathrm{j}Q_i)$ denotes the power-injection angle, $j$ denotes the imaginary unit satisfying $j^2=-1$, $\mathcal{S}_i$, $\Theta_i$, and $\mathcal{V}_i$ denote the admissible
apparent-power limit, power-injection angle range, and voltage
range, respectively.

The operating condition of the entire system is defined as
\begin{equation}
\mathcal{O}
:=
\left[
O_1^{\top},
\ldots,
O_{n_c}^{\top}
\right]^{\top}
\in\mathbb{R}^{3n_c}.
\label{eq:system_operating_condition}
\end{equation}
Accordingly, the admissible set of the operating condition is
\begin{equation}
\mathbb{O}
=
\left\{
\mathcal{O}\,\middle|\,
\begin{array}{l}
\text{feasible power-flow solution},\\
O_i\in\mathcal{A}_i,\quad i=1,\ldots,n_c
\end{array}
\right\}.
\label{eq:feasible_operating_set}
\end{equation}

For any given operating condition $\mathcal{O}\in\mathbb{O}$, the
converter and network dynamics are linearized around the corresponding
steady-state condition to establish the small-signal model of the
interconnected system. The admittance model of the $i$-th converter can be
represented as\cite{huang2024gainphase}, \cite{huang2025projecting}
\begin{equation}
-
\begin{bmatrix}
I_{d,i}\\
I_{q,i}
\end{bmatrix}
=
S_{B,i} e^{J\theta_i}
\mathcal{Y}_{\mathrm{c},i}(s,O_i)
e^{-J\theta_i}
\begin{bmatrix}
V_{d,i}\\
V_{q,i}
\end{bmatrix},
\label{eq:converter_admittance}
\end{equation}
where $s$ is the laplace variable, $[I_{d,i},I_{q,i}]^{\top}$ and $[V_{d,i},V_{q,i}]^{\top}$
denote the output current and voltage perturbations of the $i$-th
converter in a global $dq$ coordinate, and $S_{B,i}$ represents the rated
capacity of the $i$-th converter. The steady-state angle difference between the global $dq$ coordinate
and the converter's local $dq$ coordinate is denoted by $\theta_i$, and
$e^{J\theta_i}=
\left[
\begin{smallmatrix}
\cos\theta_i & -\sin\theta_i\\
\sin\theta_i & \cos\theta_i
\end{smallmatrix}
\right]$.
The $2\times2$ admittance matrix
$\mathcal{Y}_{\mathrm{c},i}(s,O_i)$ describes the converter
dynamics in the local $dq$ coordinate, whose expression is determined by
the converter control scheme and parameters, including the
synchronization and power control dynamics, and depends on the
steady-state $dq$-axis voltage and current, denoted by
$V_{d0,i}$, $V_{q0,i}$, $I_{d0,i}$, and $I_{q0,i}$.
We then explicitly parameterize $\mathcal{Y}_{\mathrm{c},i}(s,O_i)$ as
a function of $O_i$ by using
$P_i=V_{d0,i}I_{d0,i}$,
$Q_i=-V_{d0,i}I_{q0,i}$, and
$V_i=V_{d0,i}$, with $V_{q0,i}=0$ under steady-state conditions, 
see~Appendix \ref{app:converter_admittance} for the
detailed derivations.

Based on (\ref{eq:converter_admittance}), we extend it to include the dynamics of all
$n_c$ converters. let
$\mathbf{I}=[I_{d,1},I_{q,1},\ldots,I_{d,n_c},I_{q,n_c}]^{\top}$ and
$\mathbf{V}=[V_{d,1},V_{q,1},\ldots,V_{d,n_c},V_{q,n_c}]^{\top}$.
Then, we have
\begin{equation}
    -\mathbf{I}
    =[
    (\bm S_B\otimes I_2)
    e^{J\vartheta}
    \bm{\mathcal{Y}}_{C}^{N}(s,\mathcal{O})
    e^{-J\vartheta}]
    \mathbf{V},
    \label{eq:converter_admittance_assembly}
\end{equation}
where $\bm S_B
=\operatorname{diag}\{S_{B,i}\}_{i=1}^{n_c}$ is the rated capacity matrix, $e^{J\vartheta}
=\operatorname{blkdiag}\{e^{J\theta_i}\}_{i=1}^{n_c}$ is the steady-state coordinate transformation, $\bm{\mathcal{Y}}_{C}^{N}(s,\mathcal{O})
=\operatorname{blkdiag}\{\mathcal{Y}_{{\mathrm{c}},i}(s,O_i)\}_{i=1}^{n_c}$ represents the block-diagonal transfer matrix, and
$I_2$ denotes the $2 \times 2$ identity matrix.

We next establish the small-signal model of the power network. Consider the network
shown in Fig.~\ref{fig:system_model}(a), which consists
of $n_c$ converter nodes, denoted by Nodes $1\sim n_c$, $m$ interior nodes $(m\in\mathbb{Z}_{>0})$, denoted by
Nodes $n_c+1 \sim n_c+m$, and one common grouded node, denoted by Node $n_c+m+1$. 
The dynamic equation of the line connecting Node~$i$ and Node~$j$,
with $i,j\in\{1,\ldots,n_c+m+1\}$, is
\begin{equation}
\begin{bmatrix}
I_{d,ij}\\
I_{q,ij}
\end{bmatrix}
=
\mathcal{Y}_{ij}(s)
\left(
\begin{bmatrix}
V_{d,i}\\
V_{q,i}
\end{bmatrix}
-
\begin{bmatrix}
V_{d,j}\\
V_{q,j}
\end{bmatrix}
\right),
\label{eq:line_dynamics}
\end{equation}
where
$[I_{d,ij},I_{q,ij}]^{\top}$ and
$[V_{d,i},V_{q,i}]^{\top}$
are the current and voltage vectors, respectively, defined in the
global $dq$ frame, and $\mathcal{Y}_{ij}(s)$ is a $2\times2$
transfer-function matrix characterizing the line dynamics, which can
be expressed as
\begin{equation}
\mathcal{Y}_{ij}(s)
=
B_{ij}
\begin{bmatrix}
s/\omega_0+\rho& -1\\
1 & s/\omega_0+\rho
\end{bmatrix}^{-1}
=:B_{ij}\mathbf{\Gamma}(s),
\label{eq:line_admittance}
\end{equation}
where $B_{ij}=1/X_{ij}$ is the line susceptance with $X_{ij}$ being
the reactance, and $\rho$ denotes the network $R/X$ ratio. $\omega_0$ denotes the nominal frequency of the power system.

By assembling the line dynamics in~\eqref{eq:line_admittance}, the network admittance can be
expressed via its grounded Laplacian matrix
$\mathbf{B}\in\mathbb{R}^{(n_c+m)\times (n_c+m)}$, which encodes the network topology
and line susceptances with $\mathbf{B}_{ij}=-B_{ji}$ for $i\neq j$ and
$\mathbf{B}_{ii}=\sum_{j=1,j \ne i}^{n_c+m+1}B_{ij}$. By eliminating the $m$ interior
nodes via Kron reduction~{\cite{liu2024goscr}}, we obtain the reduced Laplacian
matrix $\mathbf{B}_{\rm r}\in\mathbb{R}^{n_c\times n_c}$, and the network dynamics can be described by the following $2n_c\times2n_c$
transfer-function matrix:
\begin{equation}
\mathbf{I}
=
\left[
\mathbf{B}_{\rm r}\otimes\mathbf{\Gamma}(s)
\right]\mathbf{V}
=: \bm{\mathcal{Y}}_{\rm net}(s)\mathbf{V},
\label{eq:network_dynamics}
\end{equation}
where $\mathbf{B}_{\rm r}$ is given by
$\mathbf{B}_{\rm r}
=
\mathbf{B}_1-\mathbf{B}_2\mathbf{B}_4^{-1}\mathbf{B}_3$, and
\begin{equation}
\mathbf{B}
=:
\begin{bmatrix}
\mathbf{B}_1\in\mathbb{R}^{n_c\times n_c}
&
\mathbf{B}_2\in\mathbb{R}^{n_c\times m}
\\
\mathbf{B}_3\in\mathbb{R}^{m \times n_c}
&
\mathbf{B}_4\in\mathbb{R}^{m \times m}
\end{bmatrix}.
\label{eq:network_laplacian_partition}
\end{equation}

Following~{\cite{huang2024gainphase}}, the small-signal dynamics of the
multi-converter system can be represented by the closed-loop interaction
between the converters' dynamics in~\eqref{eq:line_admittance} and the power network dynamics
in~\eqref{eq:network_dynamics} as
\begin{equation}
[
    (\bm S_B\otimes I_2)
    e^{J\vartheta}
    \bm{\mathcal{Y}}_{C}^{N}(s,\mathcal{O})
    e^{-J\vartheta}
]
\#
\bm{\mathcal{Y}}_{\rm net}^{-1}(s).
\label{eq:closed_loop_interconnection}
\end{equation}

For the subsequent analysis, we re-scale the converter's dynamics and the network dynamics following~{\cite{huang2025projecting}} and obtain the equivalent closed-loop dynamics illustrated in Fig.~\ref{fig:system_model}(b) as
\begin{equation}
[
        e^{J\vartheta}
    \widetilde{\bm{\mathcal Y}}_{C}(s,\mathcal O)
    e^{-J\vartheta}
]
\#
\widetilde{\bm{\mathcal{Y}}}_{\rm net}^{-1}(s),
\label{eq:closed_loop_interconnection}
\end{equation}
where the $i$-th block of $\widetilde{\bm{\mathcal Y}}_{C}(s,\mathcal O)$ is defined as
$\widetilde{\mathcal{Y}}_{{\mathrm{c}},i}(s,O_i)=\mathcal{Y}_{{\mathrm{c}},i}(s,O_i)\mathbf{\Gamma}^{-1}(s)$, and $\widetilde{\bm{\mathcal{Y}}}_{\rm net}={\bm S}_B^{-\frac{1}{2}}\mathbf{B}_{\rm r}{\bm S}_B^{-\frac{1}{2}}\otimes I_2$.

\subsection{DW Shell Separation Condition for Variable Operating Conditions}
\label{sec:weighted_DW}

To derive a stability condition applicable over varying operating
conditions in a model-independent form, we consider a
parameterized feedback interconnection
$G(s,\mathcal{O})\#H(s,\mathcal{O})$. The closed-loop model in
(\ref{eq:closed_loop_interconnection}) is an example of
this feedback structure. For each $\mathcal{O}\in\mathbb{O}$, assume that
$G(s,\mathcal{O})$ and $H(s,\mathcal{O})$ has no right-half-plane poles and
that $H(\mathrm{j}\omega,\mathcal{O})$ is nonsingular. According to the
generalized Nyquist criterion (GNC) \cite{zhang2025phantom}, closed-loop stability is preserved if
$I+\tau G(\mathrm{j}\omega,\mathcal{O})
H(\mathrm{j}\omega,\mathcal{O})$
remains nonsingular for all $\omega\geq0$ and a homotopy parameter $\tau\in(0,1]$. For brevity of notation, we hereafter denote
$G_s:=G(s,\mathcal{O})$, $H_s:=H(s,\mathcal{O})$,
$G_{\omega}:=G(\mathrm{j}\omega,\mathcal{O})$, and
$H_{\omega}:=H(\mathrm{j}\omega,\mathcal{O})$
whenever no ambiguity arises.
For $\tau>0$, the loss of nonsingularity is equivalent to
\begin{flalign}
&\begin{aligned}
\det\!\left[
I+\tau G_{\omega}
H_{\omega}
\right]=0
\Longleftrightarrow
\exists\,v\neq0:\;
\tau G_{\omega}v
=
-H^{-1}_{\omega}v .
\end{aligned}
\raisetag{0.8\baselineskip}
&&
\label{eq:singularity_condition}
\end{flalign}

Condition~(\ref{eq:singularity_condition}) involves an unknown vector
direction $v$. To avoid an explicit search over all possible directions,
we introduce the Davis--Wielandt (DW) shell, which collects the
corresponding directional information into a unified geometric set.
For $A\in\mathbb{C}^{n\times n}$, the DW shell is defined as
\begin{flalign}
&\operatorname{DW}(A)
=
\left\{
\begin{bmatrix}
\real(v\Hh Av)\\
\imag(v\Hh Av)\\
\|Av\|_2^2
\end{bmatrix}
:
v\in\mathbb{C}^{n},\;
\|v\|_2=1
\right\}
\subset\mathbb{R}^3 .
&&
\raisetag{0.6\baselineskip}
\label{eq:DW_definition}
\end{flalign}
Here, $(\cdot)^{\mathrm H}$ denotes the conjugate transpose and
$\|\cdot\|_2$ denotes the Euclidean norm. The DW shell allows the singularity condition in
(\ref{eq:singularity_condition}) to be formulated as a geometric
non-intersection criterion, leading to the following Theorem 1.

\begin{theorem}[DW shell separation under variable operating conditions]
\label{thm:dw_separation}
Consider the feedback interconnected system
$G_s\#H_s$ with $\mathcal{O}\in\mathbb{O}$. Suppose that, for every
$\mathcal{O}\in\mathbb{O}$, $G_s$ and $H_s$ has no right-half-plane poles
and $H_{\omega}$ is non-singular for all $\omega\geq0$. The
feedback system is stable for all $\mathcal{O}\in\mathbb{O}$ if
\begin{equation}
\operatorname{DW}(\tau G_{\omega})
\cap
\operatorname{DW}(-H_{\omega}^{-1})
=
\varnothing
\label{eq:DW_separation}
\end{equation}
for all $\mathcal{O}\in\mathbb{O}$, $\omega\geq0$, and
$\tau\in(0,1]$.
\end{theorem}

\begin{proof}
For any $\mathcal{O}\in\mathbb{O}$, $\omega\geq0$, and
$\tau\in(0,1]$, condition~(\ref{eq:DW_separation}) precludes the
existence of a nonzero vector $v$ satisfying
$
\tau G_{\omega}v=-H_{\omega}^{-1}v
$~\cite{zhang2025phantom}. 
Indeed, if such a vector existed, the normalized vector
$\hat v=v/\|v\|_2$ would generate the same DW shell point for
$\tau G_{\omega}$ and $-H_{\omega}^{-1}$, contradicting
(\ref{eq:DW_separation}). Therefore, by
(\ref{eq:singularity_condition}),
$I+\tau G_{\omega}H_{\omega}$ remains nonsingular for all
$\omega\geq0$ and $\tau\in(0,1]$. Consequently, the generalized
Nyquist winding number is preserved along the scaling from
$\tau=0$ to $\tau=1$, and the feedback system is stable for every
$\mathcal{O}\in\mathbb{O}$.
\end{proof}

Motivated by Theorem~1, we next consider a frequency-wise
nonsingular weighting that preserves the characteristic
singularity condition while reshaping the DW shells.

\begin{corollary}[Nonsingular weighting]
Under the assumptions of Theorem~1, for each
$\mathcal{O}\in\mathbb{O}$ and $\omega\geq0$, let
$R(\omega,\mathcal{O})\in\mathbb{C}^{n_R\times n_R}$ be
nonsingular and consider the weighted matrices
\begin{align}
G_R(\mathrm{j}\omega,\mathcal{O})
&=R(\omega,\mathcal{O})G_{\omega}
R(\omega,\mathcal{O}), \\
H_R(\mathrm{j}\omega,\mathcal{O})
&=R^{-1}(\omega,\mathcal{O})H_{\omega}
R^{-1}(\omega,\mathcal{O}).
\end{align}
Then $\det(I+\tau G_RH_R)=\det(I+\tau G_{\omega}H_{\omega})$ holds for every
$\tau\in(0,1]$. Consequently, separation of the DW shells of
$\tau G_R(\mathrm{j}\omega,\mathcal{O})$ and
$-H_R^{-1}(\mathrm{j}\omega,\mathcal{O})$ for all
$\mathcal{O}\in\mathbb{O}$, $\omega\geq0$, and
$\tau\in(0,1]$ certifies the stability of
$G_{s}\#H_{s}$.
\end{corollary}

\begin{proof}
Since $R(\omega,\mathcal{O})$ is nonsingular, $G_RH_R=RG_{\omega}H_{\omega}R^{-1}$, so that
$I+\tau G_RH_R=R(I+\tau G_{\omega}H_{\omega})R^{-1}$ and hence
$\det(I+\tau G_RH_R)=\det(I+\tau G_{\omega}H_{\omega})$.
DW shell separation of $\tau G_R(\mathrm{j}\omega,\mathcal{O})$ and
$-H_R^{-1}(\mathrm{j}\omega,\mathcal{O})$ excludes singularity of
$I+\tau G_RH_R$, and therefore also of $I+\tau G_{\omega}H_{\omega}$.
Thus, the GNC is satisfied, and
$G_{s}\#H_{s}$ is stable.
\end{proof}

\subsection{Weighted DW Shell Representation and Stability Criteria}
Corollary~1 indicates that nonsingular weighting preserves the closed-loop
singularity condition while allowing the geometry of the DW shells to be
adjusted. For PE-dominated systems, such flexibility can take into account complex converter-network interactions in the stability analysis and offer more accuracy than existing methods such as~\cite{huang2025projecting, baron2027impact}.

Since the converters' matrix $\bm{\mathcal{Y}}_{C}^{N}(s,\mathcal{O})$ is
block diagonal, with $\widetilde{\mathcal Y}_{C,i}(s,\mathcal O)$ denoting
the $i$-th $2\times2$ converter block, 
its frequency-dependent weighting is chosen as
$W_i(\omega,\mathcal{O})
=
\|\widetilde{\mathcal{Y}}_{C,i}(\mathrm{j}\omega,\mathcal{O})\|_2^{-1}$,
and
$W(\omega,\mathcal{O})
=
\operatorname{diag}\{W_i(\omega,\mathcal{O})\}_{i=1}^{n_c}$.
Accordingly, the weighting matrix is
\begin{equation}
R(\omega,\mathcal{O})
=
W^{1/2}(\omega,\mathcal{O})\otimes I_2 .
\label{eq:weight_definition}
\end{equation}

Applying (\ref{eq:weight_definition}) to the closed-loop model in (\ref{eq:closed_loop_interconnection}) gives the
normalized matrices
\begin{equation}\label{eq:weight_C}
\wY{C}(\mathrm{j}\omega,\mathcal{O})
=
R(\omega,\mathcal{O})
\widetilde{\bm{\mathcal Y}}_{C}(\text{j}\omega,\mathcal{O})
R(\omega,\mathcal{O}),
\end{equation}
\begin{equation}\label{eq:weight_net}
\wY{\rm net}(\mathrm{j}\omega,\mathcal{O})
=
R^{-1}(\omega,\mathcal{O})
\widetilde{\bm{\mathcal Y}}_{\rm net}(\text{j}\omega,\mathcal O)
R^{-1}(\omega,\mathcal{O}).
\end{equation}

The weighted network matrix
$\wY{\rm net}(\mathrm{j}\omega,\mathcal{O})$
incorporates the effects of converter placement and network coupling
through $R(\omega,\mathcal{O})$, which are reflected
in the stability assessment.
Meanwhile, it
remains real symmetric, allowing the DW shell of
$-\wY{\rm net}(\mathrm{j}\omega,\mathcal{O})$
to be analytically obtained from its eigenvalues, which is given by the convex hull of the modal vertices
\begin{equation}
\operatorname{DW}
(-\wY{\rm net}(\mathrm{j}\omega,\mathcal{O}))
=
\operatorname{conv}
\{p_r(\mathcal{O})\}_{r=1}^{n_c}.
\label{eq:network_modal_vertices}
\end{equation}
where 
$\lambda_r(\mathcal{O})$ with $r=1,\ldots,n_c$ denote the eigenvalues of
$\wY{\rm net}(\mathrm{j}\omega,\mathcal{O})$, $p_r(\mathcal{O})
=
[-\lambda_r(\mathcal{O}),0,
\lambda_r^2(\mathcal{O})]^{\top}$, and $\operatorname{conv}(\cdot)$ denotes the convex hull.

\begin{figure}[!t]
    \centering
    \includegraphics[width=0.95\columnwidth]{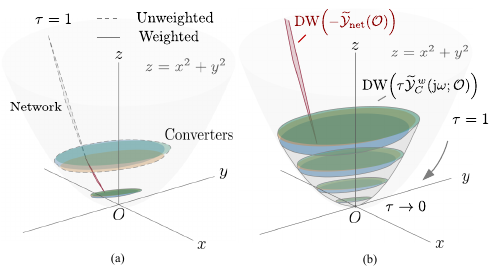}
    \vspace{6pt}
    \caption{
    Effects of weighting and $\tau$ on DW shells: (a) Unweighted and weighted converter and network DW shells at \(\tau=1\). (b) Zoomed-in view of the weighted converter shells for different $\tau$ and the network DW shell.
    }
    \label{fig:dw_weighting}
\end{figure}

As illustrated in Fig.~\ref{fig:dw_weighting} (a), the weighting changes the geometry of both the converter and network DW shells.
The scaling law with $\tau$ is preserved: multiplying $\wY{C}(\mathrm{j}\omega,\mathcal{O})$ by $\tau$ maps each DW-shell point $(x,y,z)$ to $(\tau x,\tau y,\tau^{2}z)$.
Consequently, Fig.~\ref{fig:dw_weighting} (b) shows that the converter DW shell contracts toward the origin as $\tau \to 0$, whereas the network shell remains fixed. 

Based on the DW shell separation condition in
Theorem~\ref{thm:dw_separation}, two-dimensional projections can be
used to simplify separation checks and facilitate decentralized
stability analysis. The $x$--$y$ and $x$--$z$ projections yield the
numerical range and the $x$--$z$ graph, respectively~[33]. The scaled
relative graph can also be obtained from the $x$--$z$
projection~[31],~[34]. However, they can introduce
additional conservatism because the projections may overlap even when the DW shells are separated in three dimensions. We therefore use the full weighted DW shells
of the converters and the network to evaluate the separation margin
and construct the SCOR.

\section{Stability-Constrained Operating Regions Construction in the $P$-$Q$ Operating Space}

This section first develops an exact Bloch-sphere parameterization of
the converter DW shells to enable fast computation. The separation
margin is then evaluated through parallel supporting hyperplanes, reducing
the system-level calculations. The associated critical interaction
information is further used for SCOR boundary tracing in the
admissible $P$--$Q$ operating space, avoiding exhaustive evaluation of the
entire region.
\subsection{Bloch Parameterization of Converter DW Shells}
A direct numerical construction of converter DW shells samples a
finite set of unit vectors $v$ and evaluates the corresponding quadratic
forms. Such a approach based on sampling introduces both approximation error and
high computational cost: its fidelity depends on the sampling
density, since an unsampled direction cannot be excluded from yielding
a smaller geometric separation margin. This issue becomes particularly relevant
in SCOR construction, where the DW shell geometry is examined over
multiple frequencies and operating conditions.

To avoid the directional sampling, an exact parameterization is derived for the $2\times2$
weighted converter admittance matrix $\widetilde{\mathcal Y}_{C,i}^{w}(\mathrm{j}\omega,\mathcal O)$.
Specifically, its DW shell can be represented as
\begin{equation}
\operatorname{DW}
\left(
\widetilde{\mathcal Y}_{C,i}^{w}(\mathrm{j}\omega,\mathcal O)
\right)
=
\left\{
c_i+\mathcal {S}_i b:
b\in\mathbb S^2
\right\},
\label{eq:DW_exact_parameterization}
\end{equation}
where $c_i\in\mathbb R^3$ denotes the center of the DW shell,
$\mathcal {S}_i\in\mathbb R^{3\times3}$ defines the geometric mapping from the
unit sphere to the DW shell, and
$\mathbb S^2=\{b\in\mathbb R^3:\|b\|_2=1\}$ denotes the three-dimensional
unit sphere. 

The above parameterization exploits the special structure of the
$2\times2$ converter admittance matrix. For a $2\times2$ matrix, the
rank-one projector associated with any unit vector
$v\in\mathbb C^2$ admits an exact Bloch-sphere representation~\cite{Kimura2003},
\begin{equation}
vv^{\mathrm H}
=
\frac{1}{2}
\left(
I_2+b_1\sigma_1+b_2\sigma_2+b_3\sigma_3
\right).
\label{eq:bloch_representation}
\end{equation}
where $b=[b_1,b_2,b_3]^{\top}\in\mathbb S^2$ and
$\sigma_1,\sigma_2,\sigma_3$ are the Pauli matrices. Therefore, the
continuous search over all unit vectors $v$ is transformed into a
parameterization over the unit sphere.

The three coordinates of $\operatorname{DW}
(
\widetilde{\mathcal Y}_{C,i}^{w}(\mathrm{j}\omega,\mathcal O)
)$ can be uniformly expressed as Hermitian quadratic forms by defining
$H_i=
[\widetilde{\mathcal Y}_{C,i}^{w}(\mathrm{j}\omega,\mathcal O)
+\widetilde{\mathcal Y}_{C,i}^{w\mathrm H}(\mathrm{j}\omega,\mathcal O)]/2$,
$G_i=
[\widetilde{\mathcal Y}_{C,i}^{w}(\mathrm{j}\omega,\mathcal O)
-\widetilde{\mathcal Y}_{C,i}^{w\mathrm H}(\mathrm{j}\omega,\mathcal O)]/(2\mathrm j)$,
and
$K_i=
\widetilde{\mathcal Y}_{C,i}^{w\mathrm H}(\mathrm{j}\omega,\mathcal O)
\widetilde{\mathcal Y}_{C,i}^{w}(\mathrm{j}\omega,\mathcal O)$. For any Hermitian matrix
$M\in\{H_i,G_i,K_i\}$, its quadratic form satisfies
\begin{equation}
v^{\mathrm H}Mv
=
\kappa(M)+\pi(M)^{\top}b,
\end{equation}
where $\pi(M)=[\operatorname{Re}(M_{12}),
-\operatorname{Im}(M_{12}),
\operatorname{Re}(M_{11}-M_{22})/2]^{\top}$ and $\kappa(M)=\operatorname{tr}(M)/2$. 
Hence, an analytical geometric
description of the DW shell in
(\ref{eq:DW_exact_parameterization}) can be obtained as
\begin{equation}
\begin{aligned}
c_i
&=
[\kappa(H_i),\kappa(G_i),\kappa(K_i)]^{\top},\\
\mathcal {S}_i 
&=
[\pi(H_i)^{\top},\pi(G_i)^{\top},\pi(K_i)^{\top}]^{\top}.
\end{aligned}
\end{equation}
which enables to map sampling points of the unit sphere onto different DW shells and thus avoids sampling individual DW shell. 
As shown in Fig.~\ref{fig:bloch_parameterization_margin}(a), the obtained DW shell parameterization provides a basic tool for the evaluation of the geometric separation margin and SCOR construction.

\subsection{Evaluation of the DW Shell Separation Margin}
\label{sec:decomposable_margin_evaluation}
To quantify the DW shell separation condition in Theorem~1, we
propose a geometric stability margin based on the minimum distance
between the converter and network DW shells. 
For brevity of notation, the arguments
$(\mathrm{j}\omega,\mathcal O)$ of the weighted converter and network admittance
matrices are omitted in this subsection whenever no ambiguity arises.

Owing to the inherent block-diagonal structure of
$\wY{C}$, its DW shell satisfies
\begin{equation}
\operatorname{DW}
\left(
\tau\wY{C}
\right)
=
\operatorname{conv}
\left(
\bigcup_{i=1}^{n_c}
T_{\tau}
\operatorname{DW}
\left(
\widetilde{\mathcal Y}_{C,i}^{w}
\right)
\right).
\label{eq:dw_block_decomposition}
\end{equation}
where $T_{\tau}=\operatorname{diag}\{\tau,\tau,\tau^2\}$
accounts for the scaling of the DW shell coordinates induced by
$\tau$.
This structure allows the support vector of the complete converter DW shell
along any given direction to be evaluated from the individual
$2\times2$ converter DW shells, without explicitly constructing the
DW shell associated with the full $2n_c\times2n_c$ admittance matrix.

Using the exact parameterization in
(\ref{eq:DW_exact_parameterization}), the DW shells of the converters and the network can be expressed as
\begin{equation}
\begin{aligned}
\mathcal D_{\tau}
&=
\operatorname{conv}
\left(
\bigcup_{i=1}^{n_c}
\left\{
T_{\tau}
\left(
c_i+\mathcal {S}_i b
\right):
b\in\mathbb S^2
\right\}
\right),
\\
\mathcal G
&=
\operatorname{conv}
\left\{
p_r
\right\}_{r=1}^{n_c}.
\end{aligned}
\label{eq:DW_sets}
\end{equation}

The separation between 
$\mathcal D_{\tau}$ and $\mathcal G$ can be characterized through a pair of
parallel supporting planes. Appendix~\ref{app:dw_supporting_planes} relates the directed gap between them to the Euclidean distance between the DW shells.
For a unit normal
$n=[n_1,n_2,n_3]^{\top}\in\mathbb S^2$, using
$
\min_{\|b\|_2=1}
\left(\mathcal {S}_i^{\top}T_{\tau}n\right)^{\top}b
=
-\left\|\mathcal {S}_i^{\top}T_{\tau}n\right\|_2,
$
the lower support of $\mathcal D_{\tau}$ and the upper support of
$\mathcal G$ are given by
\begin{equation}
\begin{aligned}
\alpha_{\mathcal D}^{-}(n;\tau)
&=
\min_{1\leq i\leq n_c}
\left[
n^{\top}T_{\tau}c_i
-
\left\|
\mathcal {S}_i^{\top}T_{\tau}n
\right\|_2
\right],
\\
\alpha_{\mathcal G}^{+}(n)
&=
\max_{1\leq r\leq n_c}
\left(
-n_1\lambda_r+n_3\lambda_r^2
\right).
\end{aligned}
\label{eq:DW_support}
\end{equation}

The directed gap between the two supporting planes is
\begin{equation}
\begin{aligned}
\Phi(n;\omega,\tau,\mathcal O)
&=
\alpha_{\mathcal D}^{-}(n;\tau)
-
\alpha_{\mathcal G}^{+}(n)
\end{aligned}
\label{eq:directional_clearance}
\end{equation}

\begin{figure}[!t]
    \centering
    \includegraphics[width=0.95\columnwidth]{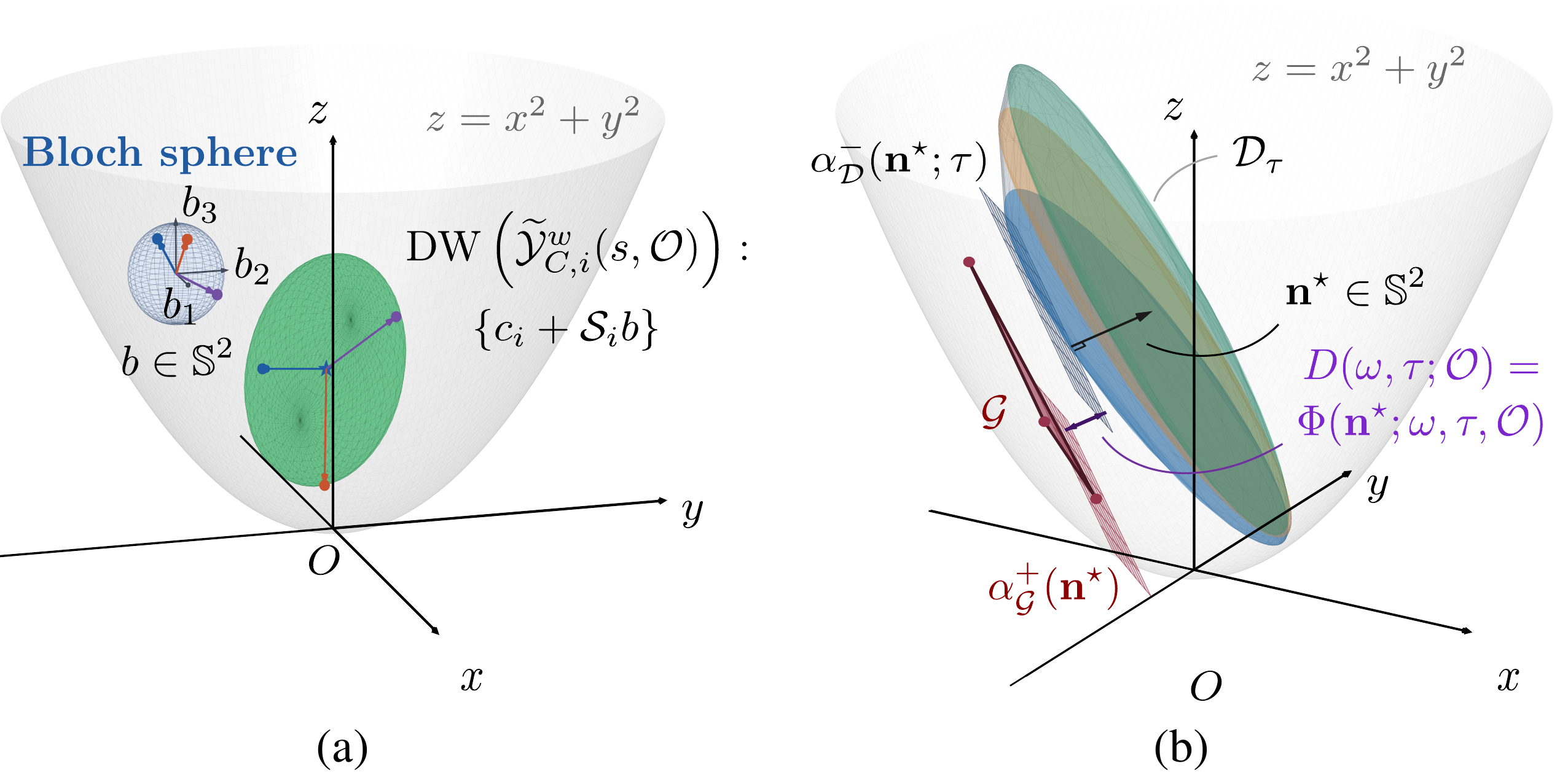}
    \vspace{10pt}
    \caption{Bloch parameterization of the converter DW shell and geometric
    evaluation of the separation margin. (a) Exact Bloch-sphere
    parameterization of a converter DW shell. (b) Supporting-plane geometry
    for the DW shell separation margin.}
    \label{fig:bloch_parameterization_margin}
\end{figure}

A positive $\Phi(n;\omega,\tau,\mathcal O)$ indicates that the two DW
shells are separated along the direction $n$.
Fig.~\ref{fig:bloch_parameterization_margin}(b) illustrates this
supporting-plane geometry.
The optimal supporting direction \(n^\star\) and the DW shell separation margin are defined as
\begin{equation}
\begin{aligned}
n^{\star}(\omega,\tau,\mathcal O)
&\in
\arg\max_{n\in\mathbb S^2}
\Phi(n;\omega,\tau,\mathcal O),
\\
D(\omega,\tau,\mathcal O)
&=
\max\{0,\Phi(n^\star;\omega,\tau,\mathcal O)\}.
\end{aligned}
\label{eq:DW_separation_margin}
\end{equation}
The separation margin $D(\omega,\tau,\mathcal O)$ admits a clear geometric
interpretation under strict separation, as formalized in the following
proposition.

\begin{proposition}
Under strict separation, the DW shell separation margin coincides with
the Euclidean distance between $\mathcal D_\tau$ and $\mathcal G$:
\begin{equation}
D(\omega,\tau,\mathcal O)
=
\operatorname{dist}(\mathcal D_\tau,\mathcal G).
\end{equation}
Furthermore, the minimum is attained at
$d^\star\in\mathcal D_\tau$ and $g^\star\in\mathcal G$, with
$
d^\star-g^\star
=
D(\omega,\tau,\mathcal O)n^\star .
$
Thus, the vector $n^\star$ gives the common normal direction at the two supporting
points and identifies the critical separation direction of the DW shells.
\end{proposition}

\begin{proof}
Let
$\delta=\operatorname{dist}(\mathcal D_{\tau},\mathcal G)$.
For any $n\in\mathbb S^2$, $d\in\mathcal D_{\tau}$, and
$g\in\mathcal G$,
\begin{equation}
\Phi(n;\omega,\tau,\mathcal O)
\leq
n^{\top}(d-g)
\leq
\|d-g\|_2.
\end{equation}
Hence,
$D(\omega,\tau,\mathcal O)\leq\delta$.

Since $\mathcal D_{\tau}$ and $\mathcal G$ are compact, there exist
$d^{\star}\in\mathcal D_{\tau}$ and
$g^{\star}\in\mathcal G$ attaining the minimum distance,
For $\delta>0$, define
$n_0=(d^\star-g^\star)/\|d^\star-g^\star\|_2$.
Under strict separation, the optimality conditions of the minimum-distance
problem imply that the supporting planes normal to $n_0$ touch
$\mathcal D_{\tau}$ at $d^{\star}$ and $\mathcal G$ at $g^{\star}$.
Therefore,
$
\Phi(n_0;\omega,\tau,\mathcal O)
=
n_0^{\top}(d^{\star}-g^{\star})
=
\delta.
$
Thus,
$D(\omega,\tau,\mathcal O)\geq\delta$, and consequently
$D(\omega,\tau,\mathcal O)=\delta$.
\end{proof}
If $\Phi(n^\star;\omega,\tau,\mathcal O)<0$ and $D(\omega,\tau,\mathcal O)= 0$, the weighted DW shells intersect
at $(\omega,\tau)$, so Corollary~1 cannot certify stability at
$\mathcal O$.
To maximize the directed gap in (\ref{eq:DW_separation_margin}) over $n$, we rotate the common normal $n$
of the supporting planes by gradient ascent on the unit
sphere. If a
unique converter $i^\star$ and a unique vertex of network DW shell $r^\star$ attain the lower and upper
supports in (\ref{eq:DW_support}), and $\mathcal{S}_{i^\star}^{\top} T_\tau n \neq 0$,  
then $\Phi(\,\cdot\,;\omega,\tau,\mathcal O)$ is differentiable at $n$.
Its gradient on the sphere is the
component of the Euclidean gradient perpendicular to $n$~\cite{boumal2023intromanifolds}, that is,
\begin{equation}
g_{\mathbb S^2}(n)
=
\left(I_3-nn^{\top}\right)
\Bigg[
T_{\tau}c_{i^{\star}}-p_{r^{\star}}
-
\frac{
T_{\tau}\mathcal {S}_{i^{\star}}\mathcal {S}_{i^{\star}}^{\top}T_{\tau}n
}{
\left\|
\mathcal {S}_{i^{\star}}^{\top}T_{\tau}n
\right\|_2
}
\Bigg],
\raisetag{3\baselineskip}
\label{eq:riemannian_gradient}
\end{equation}
where $I_3$ denotes the $3 \times 3$ identity matrix. 
When $g_{\mathbb S^2}(n)\ne0$, it gives the direction of steepest
increase of the directed gap at $n$. Rotating $n$ toward it by a trial angle $\eta>0$
gives a unit normal
\begin{equation}
n^+ = \cos(\eta)n
    + \sin(\eta)\frac{g_{\mathbb S^2}(n)}{\|g_{\mathbb S^2}(n)\|_2}.
\label{eq:dw_normal_step}
\end{equation}

An angle that increases the directed gap can be selected by backtracking line search~\cite{boumal2023intromanifolds}. We reevaluate (\ref{eq:directional_clearance}) at
$n^+$ because the supporting converter or the supporting vertex
of the network DW shell can change.
If the directed gap fails to increase, then reduce $\eta$ and recompute $n^+$.
The next iteration starts from the accepted normal.
Appendix~\ref{app:dw_normal_search} derives the gradient
in~\eqref{eq:riemannian_gradient} from the DW shell contact points
and explains why both supports need to be reevaluated at $n^+$.

For each $(\omega,\tau)$, we maximize the directed gap over the common
unit normal $n$. The smallest of these values over $\omega$ and $\tau$ defines the limiting directed gap $\Phi^\star(\mathcal O)$
\begin{equation}
\begin{aligned}
\Phi^\star(\mathcal O)
 &= \min\nolimits_{\omega,\tau}\max\nolimits_{n\in\mathbb S^2}
    \Phi(n;\omega,\tau,\mathcal O),\\
D(\mathcal O)
 &= \min\nolimits_{\omega} D(\omega,\mathcal O)
  = \max\{0,\Phi^\star(\mathcal O)\},
\end{aligned}
\label{eq:overall_DW_margin}
\end{equation}
where $\omega\ge0$, $0<\tau\le1$, and
$D(\omega,\mathcal O)=\min_\tau D(\omega,\tau,\mathcal O)$.

For computational efficiency, the search starts from several normals at the first
frequency for each $\tau$. The candidate with the largest directed gap at each frequency
initializes the search at the next. A broadband sweep identifies
frequencies with small $D(\omega,\mathcal O)$ for local refinement, shown in
Appendix~\ref{app:frequency search and local refinement}.

Under the assumptions of Theorem~\ref{thm:dw_separation},
Corollary~1 certifies closed-loop stability when
$D(\mathcal O)>0$. At a given operating condition $\mathcal O$,
the calculation of limiting directed gap identifies a supporting converter
and a supporting vertex of the network DW shell. This converter-network
interaction is defined by
$
\zeta=(\omega_\zeta,\tau_\zeta,i_\zeta,r_\zeta,n_\zeta)$,
where $\omega_\zeta$ is the angular frequency, $\tau_\zeta$ is
the scaling parameter of converter DW shell, $n_\zeta$ is a common unit normal to the supporting
planes that maximizes the directed gap. Along $n_\zeta$, 
$i_\zeta$ denotes the supporting converter, $r_\zeta$ identifies the supporting vertex
of the network's DW shell.

\subsection{SCOR Construction}
\label{sec:operating_region_construction}
Within the admissible operating region $\mathbb O$ in (\ref{eq:feasible_operating_set}), the SCOR
$\mathbb O_{\mathrm{SCOR}}$ and the part of its boundary $\mathcal B_D$ determined by DW shell separation are
\begin{equation}
\begin{aligned}
\mathbb O_{\mathrm{SCOR}}
  &= \{\mathcal O\in\mathbb O : D(\mathcal O)>0\},\\
\mathcal B_D
  &= \{\mathcal O\in\mathbb O : D(\mathcal O)=0\}.
\end{aligned}
\label{eq:SCOR_boundary}
\end{equation}

A direct search for the SCOR boundary in the $2n_c$-dimensional
$P$-$Q$ operating space becomes impractical as $n_c$ increases.
An efficient method for constructing the SCOR  is therefore proposed 
based on the critical converter-network interactions identified in
Section~\ref{sec:decomposable_margin_evaluation}. The search for the SCOR boundary in Algorithm~1 first
locates an initial boundary operating condition $\mathcal{O}_b \in \mathcal B_D$ from a stable interior operating condition $\mathcal{O}_0 \in \mathbb O_{\mathrm{SCOR}}$
and then traces neighboring operating conditions along the boundary. The detailed procedure is presented below.
\subsubsection{Locating an Initial Boundary Operating Condition}
\label{locate first boundary operating condition}
\begin{figure}[!t]
    \centering
    \includegraphics[width=0.98\columnwidth]{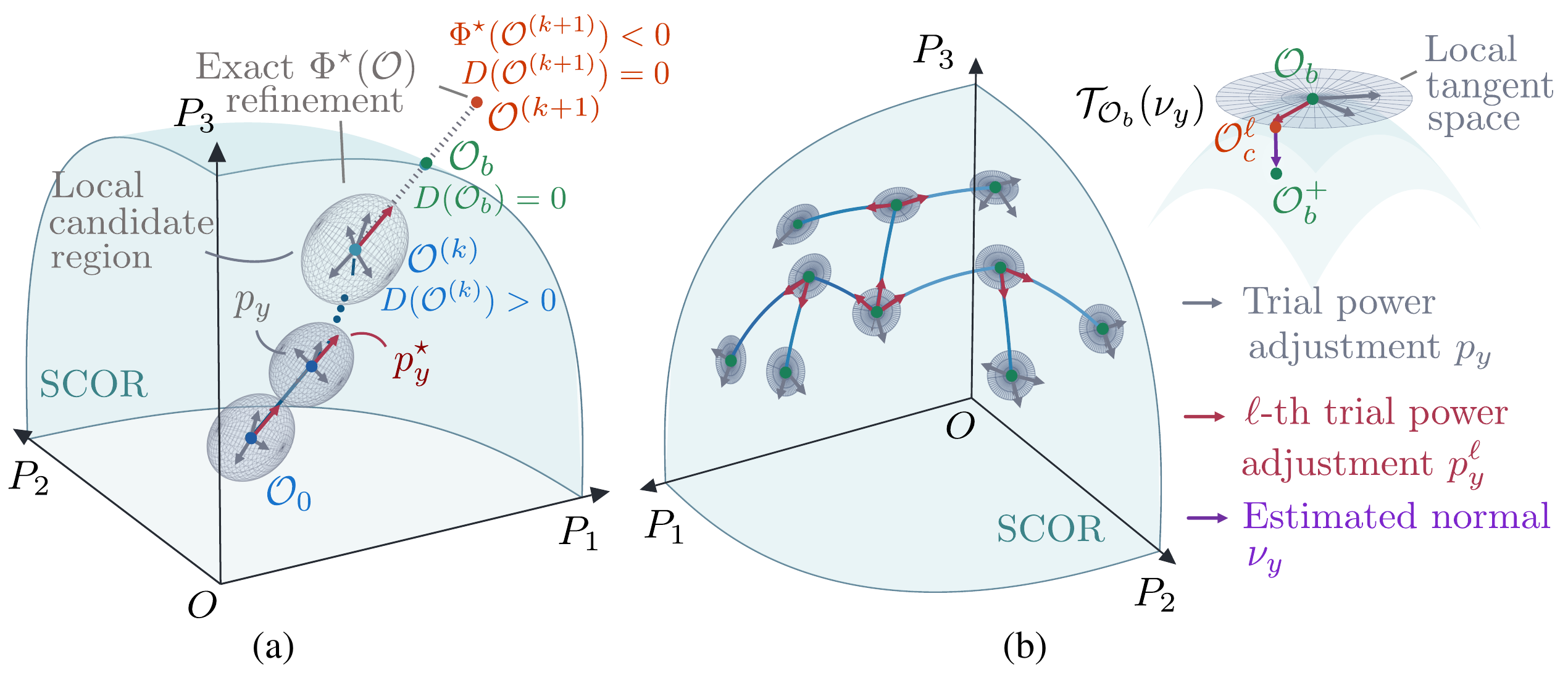}
    \vspace{3.5mm}
    \caption{Illustration of the SCOR construction in a three-dimensional
    operating space. (a) Search from an interior stable operating condition to a
    verified zero-margin boundary operating condition. (b) Local boundary tracing using
    tangent trials and normal correction.}
    \label{fig:SCOR_construction}
\end{figure}

To locate an initial
boundary operating condition $\mathcal O_b$, the boundary search in 
Fig.~\ref{fig:SCOR_construction}(a) starts from $\mathcal O^{(0)}=\mathcal O_0$ and aims to find power adjustments $p_y\in\mathbb R^{2n_c}$ that
progressively reduce the DW shell separation margin.
The elements in $p_y$
specify the trial adjustment in the active and reactive power setpoints of each converter~$i$.
To guide this search, a local predictor is introduced to estimate the
minimum limiting directed gap after a trial power adjustment $p_y$ as
\begin{equation}
  \widehat D_{\mathrm{loc}}(p_y)
  =
  \min_{\zeta\in\mathscr R(\mathcal O)}
  \left[m_\zeta(\mathcal O)+q_{\zeta,y}^{\top}p_y\right],
  \quad
  \|p_y\|_2\leq\delta_s,
\label{eq:local predictor}
\end{equation}
where
$\mathscr R(\mathcal O)$ contains the critical converter-network interaction $\zeta$ at operating condition $\mathcal O$ and other
interactions near the critical frequency whose directed gaps are close
to the limiting directed gap $\Phi^\star(\mathcal O)$. Here, $\mathscr R(\mathcal O)$
allows the predictor to account for a possible switch in the dominant
converter under a larger trial power adjustment. For each $\zeta$, the predictor estimates the directed
gap at $\mathcal O$ by adding the first-order change
$q_{\zeta,y}^{\top}p_y$ to the current directed gap $m_\zeta(\mathcal O)$, where
$q_{\zeta,y}$ is the sensitivity of $\Phi^\star(\mathcal O)$ and
$\delta_s$ is the local search radius.

To find the power adjustment $p_y^\star$ that gives the largest predicted reduction
in the DW shell separation margin, the search minimizes the local
predictor $\widehat D_{\mathrm{loc}}(p_y)$ over a admissible range of trial adjustments that satisfies $\|p_y\|_2\leq\delta_s$. Different
$p_y$ within this range around the current operating
condition $\mathcal O^{(k)}, k\in\mathbb{Z}_{\geq 0}$ form the local candidate region. Within this region, the
selected adjustment $p_y^\star$ is applied to $\mathcal O^{(k)}$ and solves
the power flow to obtain the next trial operating condition $\mathcal O^{(k+1)}$. If the
limiting directed gap $\Phi^\star(\mathcal O^{(k+1)})>0$,
the search updates the predictor and repeats the procedure.

The search uses the local predictor to select power adjustments until the evaluated limiting directed gap $\Phi^\star(\mathcal O)$
first becomes nonpositive. A zero gap identifies the boundary
operating condition directly. If the gap is negative, the trial
operating condition $\mathcal O^{(k+1)}$ and the preceding operating condition $\mathcal O^{(k)}$ bracket
the boundary along the selected power adjustment $p_y^\star$. As detailed in
Algorithm~1, the search refines this interval by bisection until it
locates an initial boundary operating condition $\mathcal O_b$
that satisfies $|\Phi^\star(\mathcal O_b)|\leq\epsilon_{\mathrm{bd}}$, where $\epsilon_{\mathrm{bd}}$ is the absolute gap tolerance.

\begin{table}[t]
\small
\setlength{\parindent}{0pt}
\setlength{\parskip}{0pt}

\newcommand{\scorhead}[1]{\par\smallskip\noindent\textbf{#1}\par\nobreak}
\newcommand{\scorstep}[2]{%
  \par\noindent\hangindent=1.6em\hangafter=1
  \makebox[1.6em][l]{#1}#2\par}

\refstepcounter{algorithm}
\label{alg:scor_construction}
\hrule height 0.6pt\relax
\vskip 2pt
\textbf{Algorithm~\thealgorithm}\quad\textsc{SCOR Construction}\par
\vskip 2pt
\hrule height 0.4pt\relax
\vskip 2pt
\textbf{Input:} A stable operating condition
$\mathcal O_0\in\mathbb O_{\mathrm{SCOR}}$, frequency search settings,
local search radius $\delta_s$, absolute gap tolerance
$\epsilon_{\mathrm{bd}}$, and target value for the number of boundary operating conditions $N_{\mathcal O_{b}}$.\par

\par\vskip 2pt\hrule height 0.4pt\relax
\scorhead{Subroutine: Evaluate the limiting directed gap $\Phi^\star(\mathcal O)$}
\scorstep{a)}{Solve the power flow for the given active and reactive
powers. Reject infeasible trials. At an admissible $\mathcal O$, update
the converter and network admittance matrices in~\eqref{eq:closed_loop_interconnection}.}
\scorstep{b)}{Evaluate $\Phi^\star(\mathcal O)$ and $D(\mathcal O)$
using~\eqref{eq:overall_DW_margin} and retain $\mathscr R(\mathcal O)$.}

\par\vskip 2pt\hrule height 0.4pt\relax
\scorhead{Main routine: SCOR construction}
\scorhead{1. Locate the first boundary operating condition}
\scorstep{a)}{Set $\mathcal O^{(0)}=\mathcal O_0$ and $k=0$.
Evaluate $\Phi^\star(\mathcal O^{(0)})$.}
\scorstep{b)}{At $\mathcal O^{(k)}$, use the sensitivities of 
$\zeta \in \mathscr R(\mathcal O)$ to form the predictor in~\eqref{eq:local predictor}.
Select $p_y^\star$ that minimizes
$\widehat D_{\mathrm{loc}}(p_y)$ for $\lVert p_y\rVert_2\leq\delta_s$.}
\scorstep{c)}{Apply $p_y^\star$ and evaluate
$\Phi^\star(\mathcal O^{(k+1)})$. If $\Phi^\star(\mathcal O^{(k+1)})>0$, increase $k$ by one and
return to 1(b). If $\Phi^\star(\mathcal O^{(k+1)})=0$, set $\mathcal O_b=\mathcal O^{(k+1)}$ and
go to 2(a). If $\Phi^\star(\mathcal O^{(k+1)})<0$, set $\mathcal O_L=\mathcal O^{(k)}$ and
$\mathcal O_R=\mathcal O^{(k+1)}$ as the endpoints in 1(d)--1(e) to obtain $\mathcal O_b$.}
\scorstep{d)}{Set each independent active or reactive power setpoint to the midpoint
of its two endpoint values. Obtain the midpoint operating 
condition $\mathcal O_m$ and evaluate $\Phi^\star(\mathcal O_m)$.}
\scorstep{e)}{%
\begingroup%
\addtolength{\abovedisplayskip}{-2.5pt}%
\addtolength{\belowdisplayskip}{-2.5pt}%
\addtolength{\abovedisplayshortskip}{-2.5pt}%
\addtolength{\belowdisplayshortskip}{-2.5pt}%
If $|\Phi^\star(\mathcal O_m)|\leq\epsilon_{\mathrm{bd}}$, set $\mathcal O_b=\mathcal O_m$. Otherwise, update
\[
(\mathcal O_L,\mathcal O_R)\leftarrow
\begin{cases}
(\mathcal O_m,\mathcal O_R),
& \Phi^\star(\mathcal O_L)\Phi^\star(\mathcal O_m)>0,\\
(\mathcal O_L,\mathcal O_m),
& \text{else},
\end{cases}
\]
and repeat 1(d)--1(e).%
\endgroup
}

\scorhead{2. Trace neighboring boundary operating conditions}
\vskip 2pt
\scorstep{a)}{At $\mathcal O_b$, get $\nu_y$ and $p_y^\ell$ in~\eqref{eq:local tangent space}. Apply $p_y^\ell$ and evaluate
$\Phi^\star(\mathcal O_c^\ell)$. If
$|\Phi^\star(\mathcal O_c^\ell)|\leq\epsilon_{\mathrm{bd}}$, set
$\mathcal O_b^+=\mathcal O_c^\ell$. Otherwise, go to 2(c).}
\scorstep{b)}{%
\begingroup%
\addtolength{\abovedisplayskip}{-2.5pt}%
\addtolength{\belowdisplayskip}{-2.5pt}%
\addtolength{\abovedisplayshortskip}{-2.5pt}%
\addtolength{\belowdisplayshortskip}{-2.5pt}%
Vary $\alpha$ along $\nu_y$ and evaluate
$\Phi^\star_\alpha=\Phi^\star(\mathcal O(y_c+\alpha\nu_y))$.
If $\Phi^\star_{\alpha_L}\Phi^\star_{\alpha_R}<0$ at two admissible trials $\alpha_L$ and $\alpha_R$, set $\alpha^{+}=(\alpha_L+\alpha_R)/2$.
If \(|\Phi^\star(\alpha^+)|\le\epsilon_{\mathrm{bd}}\), set \(\mathcal O_b^+=\mathcal O(y_c+\alpha^+\nu_y)\). 
Otherwise, update
\[
(\alpha_L,\alpha_R)\leftarrow
\begin{cases}
(\alpha^+,\alpha_R),
& \Phi^\star_{\alpha_L}\Phi^\star_{\alpha^+}>0,\\
(\alpha_L,\alpha^+),
& \text{else},
\end{cases}
\] 
and repeat 2(b).%
\endgroup
}
\vskip 2pt
\scorstep{c)}{Use each  $\mathcal O_b^+$ as a new starting point. Repeat 2(a)-(c) until the number of $\mathcal O_b$ reaches
$N_{\mathcal O_{b}}$.}

\smallskip\hrule height 0.4pt\relax
\vskip 2pt
\textbf{Output:} Boundary operating conditions of SCOR.\par
\smallskip\hrule height 0.6pt\relax
\end{table}

\subsubsection{Tracing Neighboring Boundary Operating Conditions}
\label{sec:boundary tracing}
To construct the SCOR boundary, the search extends from the initial
boundary operating condition $\mathcal O_b$ to multiple neighboring
boundary operating conditions.
As shown in Fig.~\ref{fig:SCOR_construction}(b), the boundary search then starts from $\mathcal O_b$ and 
locates these neighboring operating conditions by combining a tangent
search with a correction along the estimated boundary normal. 

To determine the power adjustments $p_y$ for the tangent search at $\mathcal O_b$, the search uses
the sensitivities $q_\zeta$ in~\eqref{eq:local predictor} for the interactions in $\mathscr R(\mathcal O_b)$ to construct a local
tangent space.
If $\mathscr R(\mathcal O_b)$ contains a single interaction $\zeta$, its sensitivity $q_{\zeta,y}$ gives the boundary
normal direction $q_y$ directly. 
Otherwise, $q_y$ is
the weighted average sensitivity of multiple interactions, with weights given in
Appendix~\ref{app:scor_tracing}. For $q_y\neq 0$, the estimated unit
boundary normal $\nu_y=q_y/\lVert q_y\rVert_2$ defines the local
tangent space
\begin{equation}
  \mathcal T_{\mathcal O_b}(\nu_y)
  = \{p_y : \nu_y^\top p_y = 0\}.
\label{eq:local tangent space}
\end{equation}
where $\mathcal T_{\mathcal O_b}(\nu_y)$ contains all trial power
adjustments $p_y$ orthogonal to $\nu_y$. The search selects trial
power adjustments in different tangent directions and denotes the
$\ell$-th selected power adjustment by $p_y^\ell$. For $p_y^\ell$, the
search solves the power flow to obtain the
corresponding trial operating condition $\mathcal O_c^\ell$, which provides a starting point to locate a neighboring
boundary operating condition along the estimated normal $\nu_y$.

Only a tangent power adjustment $p_y^\ell$ may place $\mathcal O_c^\ell$ on
either side of the SCOR boundary. To locate a new boundary operating condition $\mathcal O_b^+$, the search
determines the normal correction along $\nu_y$ by evaluating the limiting
directed gap $\Phi^\star(\mathcal O_c^\ell)$. If $|\Phi^\star(\mathcal O_c^\ell)|\leq
\epsilon_{\mathrm{bd}}$, the search accepts $\mathcal O_b^+=\mathcal O_c^\ell$ directly.
Otherwise, the search applies a correction $\alpha\nu_y$ to
$\mathcal O_c^\ell$. For each trial value of $\alpha$, the search
reevaluates the limiting directed gap. The corrected operating
condition is accepted when
\begin{equation}
  \bigl|\Phi^\star(\mathcal O_b^+)\bigr|\leq\epsilon_{\mathrm{bd}},
  \quad
  \mathcal O_b^+=\mathcal O(y_c+\alpha\nu_y),
\end{equation}
where $y_c\in\mathbb R^{2n_c}$ is the vector of active and
reactive power setpoints corresponding to $\mathcal O_c^\ell$.

Each $\mathcal O_b^+$ can
serve as a new starting point for a further search. At $\mathcal O_b^+$,
the search recomputes the local tangent space and boundary normal and
repeats the procedure to locate additional neighboring boundary
operating conditions until a stopping condition is met, e.g.,
when the number of boundary operating conditions reaches
the target value $N_{\mathcal O_b}$.

\begin{figure}[!t]
    \centering
    \includegraphics[width=\columnwidth]{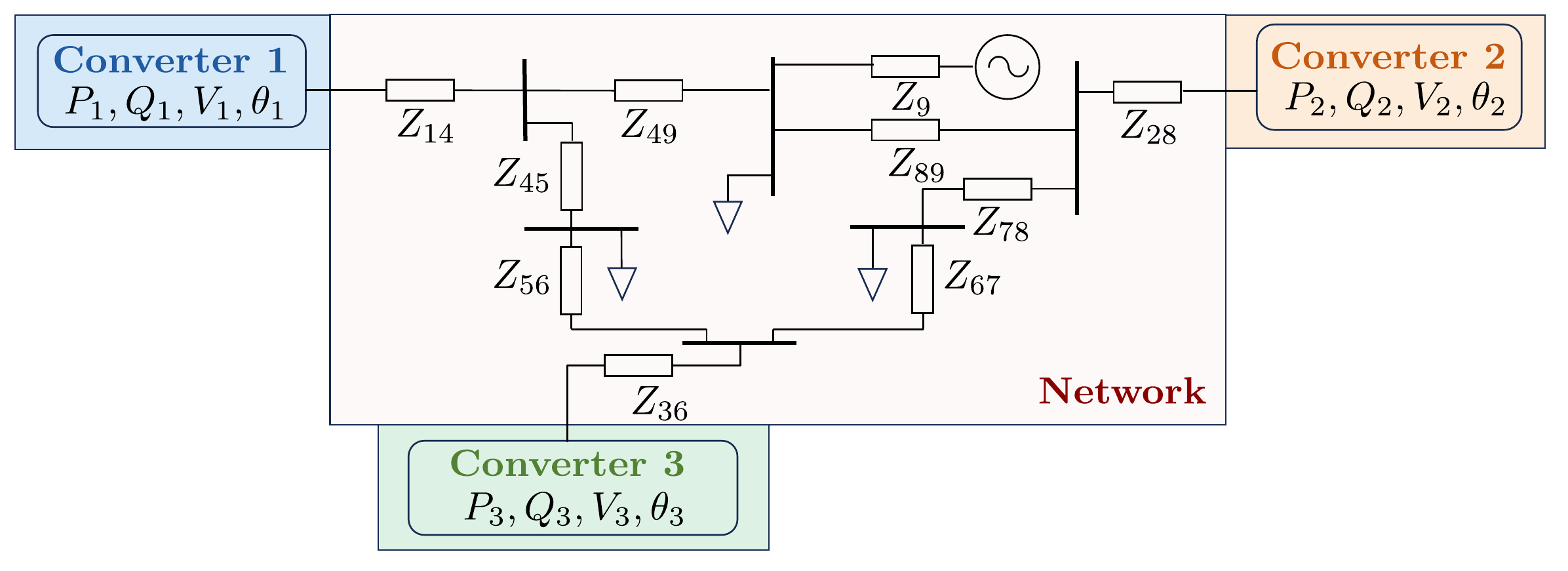}
    \vspace{0.2\baselineskip}
    \caption{Three-converter system used in the case study.}
    \label{fig:ieee9nodes}
\end{figure}
\section{Case Studies}
\label{sec:case_studies}
This section validates the effectiveness of the DW shell separation condition and SCOR construction using a
three-converter system and a modified IEEE 68-bus system.
\subsection{Case Study of a Three-Converter System}
\label{sec:three-converter case}
This case examines the effectiveness of the proposed
DW shell separation condition, the influence of converter dynamics on the DW shell
separation margin, and compares the constructed SCOR boundary with the eigenvalue-based
stability boundary. Appendix~\ref{app:three_converter_parameters} lists the parameters of the three-converter system.

\subsubsection{Frequency-Domain and Time-Domain Validation}
The frequency-domain analysis first examines whether the proposed
DW shell separation margin correctly identifies the critical converter-network interaction
and the associated stability margin. 

\begin{figure}[!t]
    \centering
    \includegraphics[width=1\columnwidth]{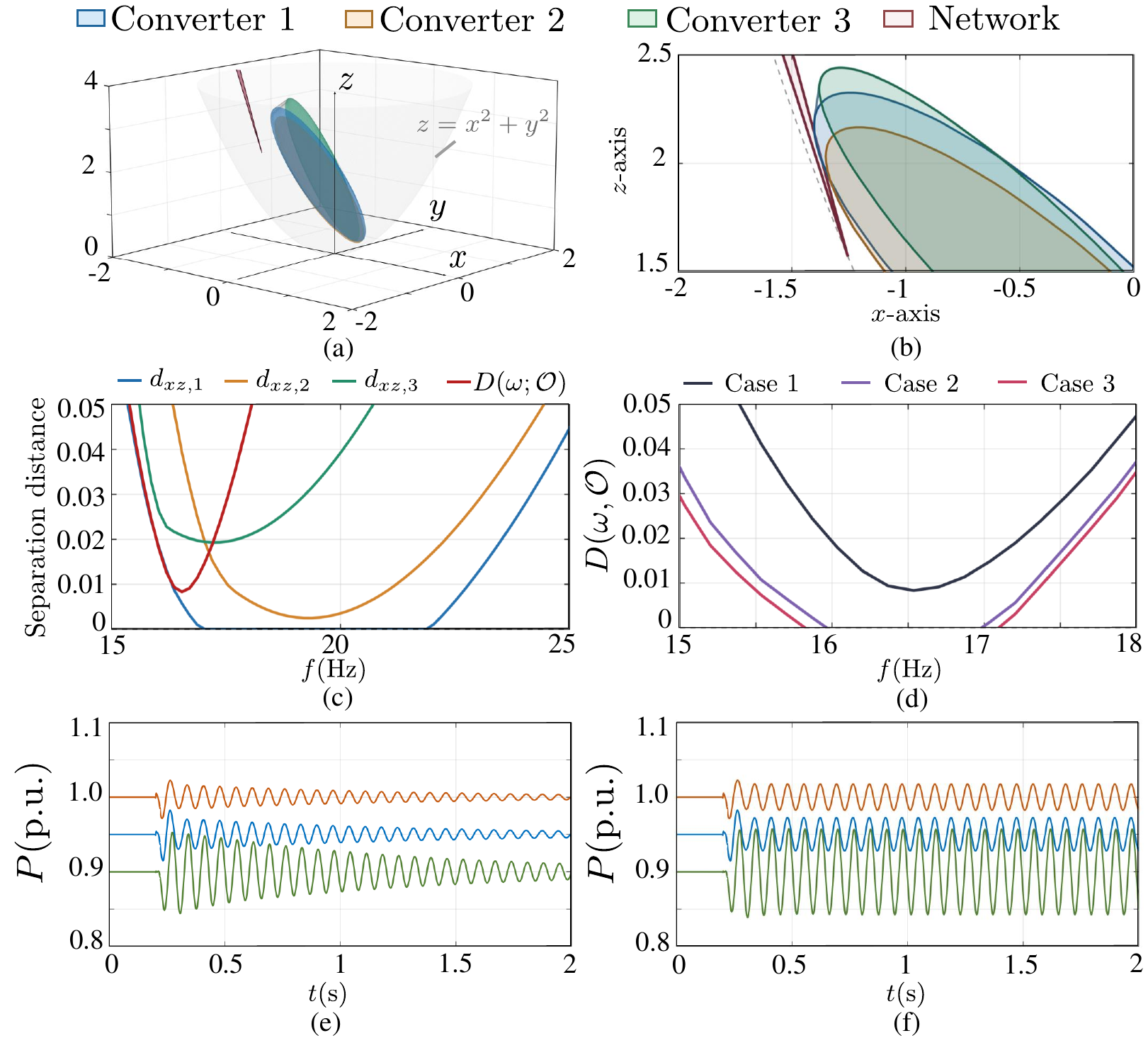}
    \vspace{0\baselineskip}
    \caption{Frequency-domain and time-domain validation on the three-converter
    system: (a) full-dimensional DW shells at $f=21.5$ Hz, (b) corresponding
    $x$-$z$ projections, (c) distances $d_{xz,i}$ between the $x$-$z$ projections of
    the DW shells of Converter~$i$ and the network, $i=1,2,3$,
    and the DW shell separation margin $D(\omega,\mathcal{O})$
    for Case~1, (d) DW shell separation margins for PLL bandwidths
    $[90,80,28]$, $[90,80,35]$, and $[90,80,36.5]$ rad/s in Cases~1-3,
    respectively, and active-power responses for (e) Case~1 and (f) Case~2.}
    \label{fig:three_ibr_case}
\end{figure}

For Case 1, the DW shell separation margin $D(\omega,\mathcal{O})$ reaches its minimum at
$f=16.52$ Hz, with $\tau^\star=1$, as shown in Fig.~\ref{fig:three_ibr_case}(c).
At $f=21.5$~Hz, the $x$--$z$ projections of Converter~1 and
the network overlap in Fig.~6(b), giving $d_{xz,1}=0$ in
Fig.~\ref{fig:three_ibr_case}(c). However, in this case their DW shells remain separated in Fig.~\ref{fig:three_ibr_case}(a).
A separating plane must therefore have a normal with a nonzero
component along the DW shell $y$-axis, which the projection omits. These results illustrate the additional conservatism
introduced by dimensional projection and support the use of the
three-dimensional DW shell separation condition in SCOR construction.

The influence of converter dynamics on the separation margin is
examined by varying the phase-locked loop (PLL) bandwidth of Converter~3, with the grid strength characterized by a generalized
short-circuit ratio (gSCR) of 1.6~\cite{dong2019gscr}. The PLL
bandwidths of Converters~1 and~2 are fixed at 90 and 80~rad/s,
respectively, whereas that of Converter~3 is set to 28, 35, and
36.5~rad/s in Cases~1-3. As shown in Fig.~\ref{fig:three_ibr_case}(d), the minimum
$D(\omega,\mathcal O)$ decreases with increasing PLL bandwidth,
while $\tau^\star=1$ remains unchanged. The corresponding time-domain responses are shown in
Fig.~\ref{fig:three_ibr_case}(e)-(f). Case~1 returns to the steady state after the disturbance,
whereas Case~2 exhibits sustained oscillations with very low damping.
The dynamic response is consistent with the frequency-domain analysis.

\begin{figure}[!t]
    \centering
    \includegraphics[width=\columnwidth]{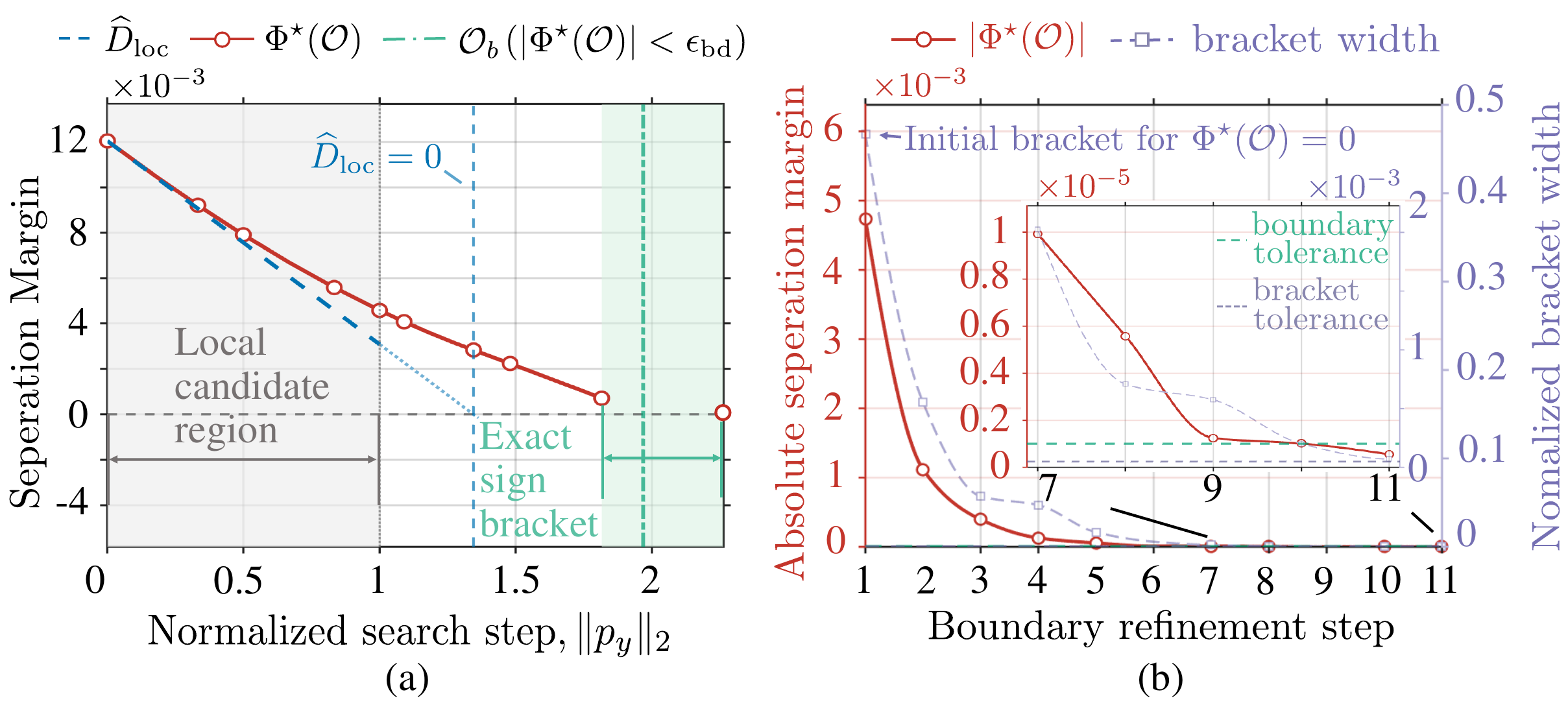}
    \vspace{0\baselineskip}
\caption{Numerical behavior of the boundary
search in the three-converter system. (a) Local predictor and evaluated directed gap along the search step.
(b) $\abs{\Phi^\star(\mathcal O)}$ and normalized bracket width
during boundary refinement.}
    \label{fig:branch_guided_search}
    \vspace{0.3\baselineskip}
\end{figure}

Fig.~\ref{fig:branch_guided_search}(a) compares the local prediction $\widehat D_{\mathrm{loc}}(p_y)$
with the limiting directed gap $\Phi^\star(\mathcal O)$ in~\eqref{eq:overall_DW_margin} evaluated along the selected power adjustment.
The predictor tracks the decrease of $\Phi^\star(\mathcal O)$ within the local candidate
region. At the
extrapolated zero of $\widehat D_{\mathrm{loc}}$, the evaluated limiting directed gap $\Phi^\star(\mathcal O)$
is still positive. The search therefore continues in the same direction
and the refinement begins in the exact sign bracket when 
$\Phi^\star(\mathcal O)$ changes sign between two successive
admissible trial operating conditions.
In Fig.~\ref{fig:branch_guided_search}(b), the normalized bracket width
decreases, and the $\abs{\Phi^\star(\mathcal O)}$ falls below the boundary tolerance $\epsilon_{\rm bd}=10^{-6}$
within 11 refinement steps. The combined search can thus rapidly and
accurately locate an initial boundary operating condition $\mathcal O_b$ from
which to trace the SCOR boundary.

\subsubsection{SCOR Construction of a Three-converter System}
\label{sec:three-converter SCOR}
\begin{figure}[!t]
    \centering
    \includegraphics[width=\columnwidth]{\detokenize{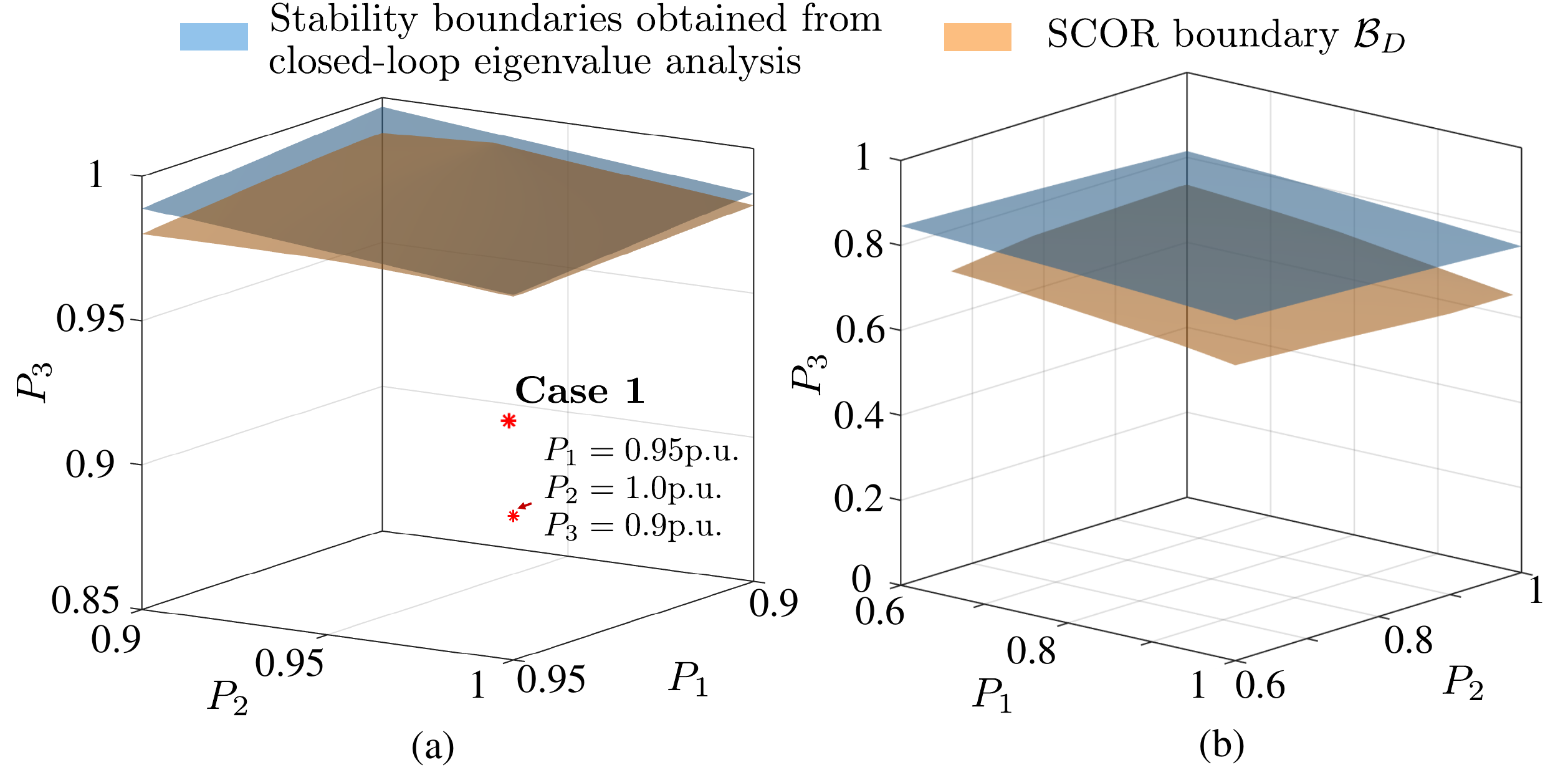}}
    \vspace{0\baselineskip}
    \caption{Comparison of SCOR boundaries and the eigenvalue-based reference
    stability boundaries in the active-power space for two parameter
    combinations. (a) PLL bandwidths $[90,80,28]$ rad/s and
    $\mathrm{gSCR}=2.0$, with the red asterisk marking the operating point
    corresponding to Fig.~\ref{fig:three_ibr_case}(e). (b) PLL bandwidths $[40,20,95]$ rad/s and
    $\mathrm{gSCR}=1.9$.}
    \label{fig:q0_feasible_region_comparison}
\end{figure}

Fig.~\ref{fig:q0_feasible_region_comparison} compares the SCOR boundary with the reference stability boundary obtained
from closed-loop eigenvalue analysis for two parameter settings. In both
cases, the SCOR boundary remains inside the reference stability boundary. Thus, $\mathbb O_{\rm SCOR}$ provides a certified inner approximation of
the stable operating region. The difference between the two boundaries
reflects the sufficient nature of the DW shell separation condition.

All computations were performed in MATLAB R2025a on an AMD Ryzen
7 7800X3D processor without parallel execution. At each frequency, the Bloch parameterization and DW shell separation margin optimization
require approximately 20~ms and 50~ms, respectively. The complete SCOR construction with $N_{\mathcal O_b}=55000$ in Fig.~\ref{fig:q0_feasible_region_comparison}(b) requires approximately 605~s, 
while the closed-loop eigenvalue analysis would require about 5570~s to construct a reference stability boundary with
only 10000 boundary operating conditions. These results show that the proposed method substantially improves
the computational efficiency of SCOR construction.
\subsection{Case Study of a Modified IEEE 68-Bus System}
\label{sec:68bus case}
This case examines the applicability of the proposed method to a larger
heterogeneous power system, the identification of switches in the dominant converter 
as operating conditions vary, and the counterintuitive stability
improvement following a regional power increase.
The minimum DW shell separation margin is attained at
$\tau^\star=1$ in these cases.

\begin{figure}[!t]
\centering
\makeatletter
\def\@IEEEfigurecaptionsepspace{\vspace*{0.15\baselineskip}}
\makeatother
\includegraphics[width=\columnwidth]{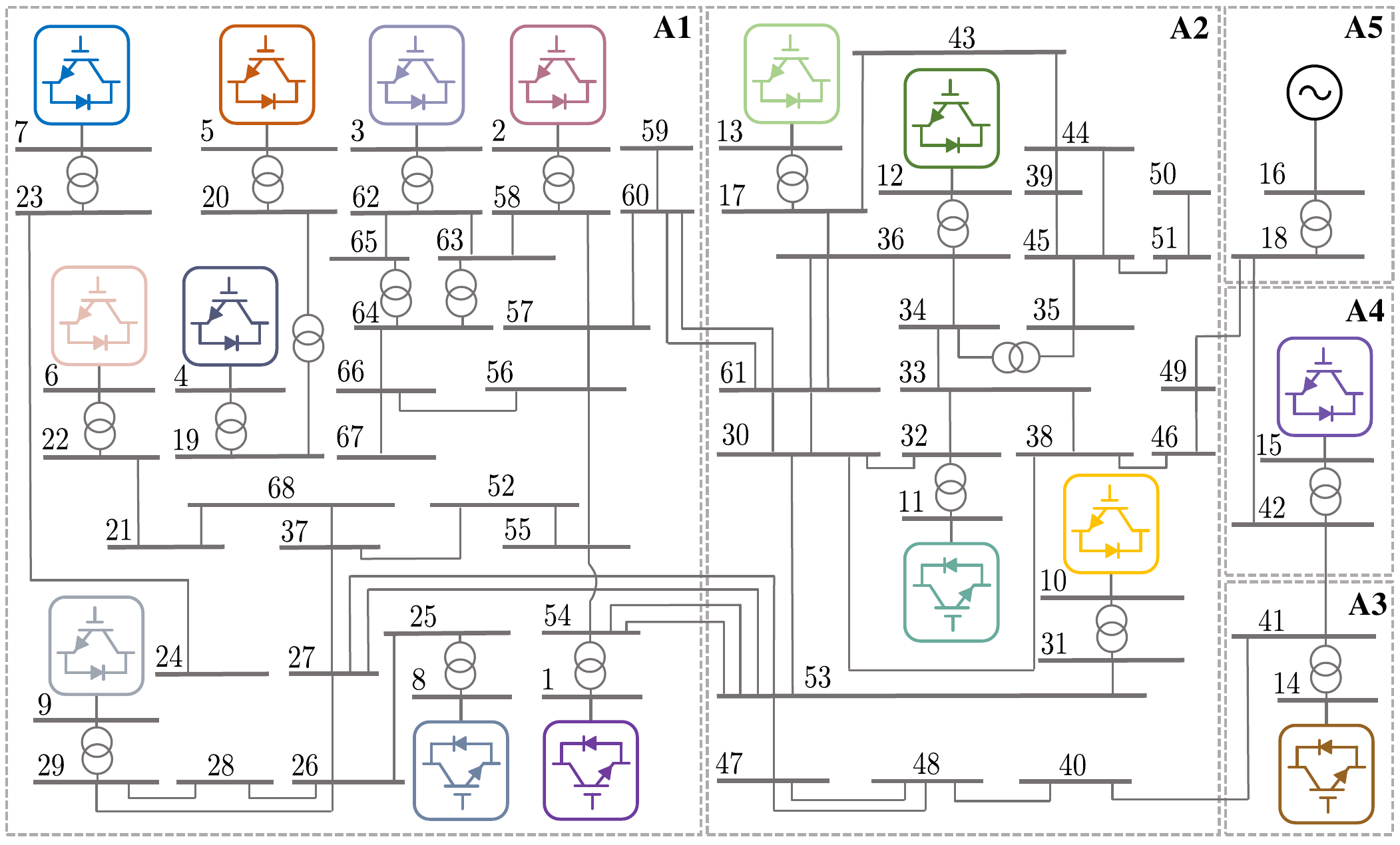}
\caption{Topology of the modified IEEE 68-bus system.}
\label{fig:ieee68_topology}
\end{figure}

The modified IEEE 68-bus system in Fig.~\ref{fig:ieee68_topology}
contains 15 heterogeneous GFL converters at Buses~1--15, an infinite
source at Bus~16, and 83 lines. 
Appendix~\ref{app:ieee68} provides the converter and network parameters,
operating conditions, disturbances, and DW shell weights.

\subsubsection{Different Converter Output Patterns on the SCOR Boundary}
\label{sec:output patterns}
\begin{figure}[!t]
\centering
\makeatletter
\def\@IEEEfigurecaptionsepspace{\vspace*{0.15\baselineskip}}
\makeatother
\includegraphics[width=\columnwidth]{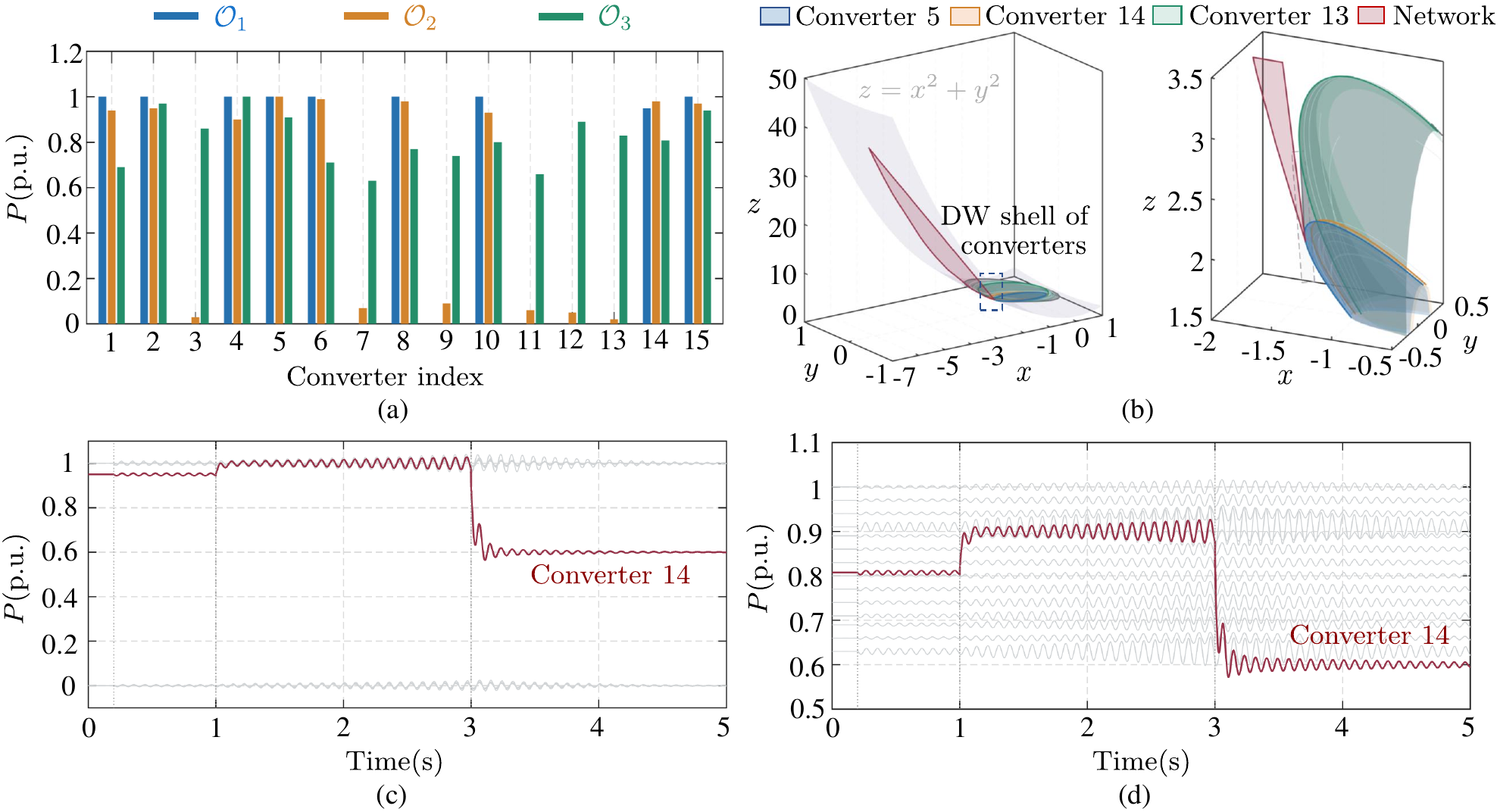}
\vspace{-1.5\baselineskip}
\caption{SCOR boundaries and dynamic responses.
(a) Active powers at $\mathcal O_1$--$\mathcal O_3$.
(b) DW shells at $\mathcal O_1$.
(c), (d) Active-power responses starting from $\mathcal O_1$ and
$\mathcal O_3$, respectively.}
\label{fig:ieee68_applicability}
\end{figure}

At $\mathrm{gSCR}=2.23$,
Fig.~\ref{fig:ieee68_applicability}(a) shows that the method can identify different types
of operating conditions on the SCOR boundary: some converters have zero output at $\mathcal O_1$,
Some converters inject no active power at $\mathcal O_1$, some operate
at low but nonzero output at $\mathcal O_2$, and most operate at high
output at $\mathcal O_3$. 
At $\mathcal O_1$ and $\mathcal O_3$, the DW shell separation
margin reaches zero at 12.50 and 12.14~Hz, respectively.

In Fig.~10(c) and (d), a voltage dip of $0.02$~p.u.\
is applied at $t=0.2$~s and cleared $0.02$~s later,
exciting sustained oscillations at $\mathcal O_1$ and $\mathcal O_3$.
Increasing the active-power reference of Converter~14
at $t=1$~s from $0.95$ to $1.00$~p.u.\ for $\mathcal O_1$
and from $0.81$ to $0.90$~p.u.\ for $\mathcal O_3$
makes the oscillations grow.
Reducing the reference to $0.60$~p.u.\ at $t=3$~s
makes the oscillations decay. The results confirm the accuracy of the
boundary operating conditions located by the proposed search.
\subsubsection{Identification of Dominant-Converter Switching}
\label{sec:dominant-converter switch}
\begin{figure}[!t]
\centering
\makeatletter
\def\@IEEEfigurecaptionsepspace{\vspace*{-0.3\baselineskip}}
\makeatother
\includegraphics[width=0.905\columnwidth]{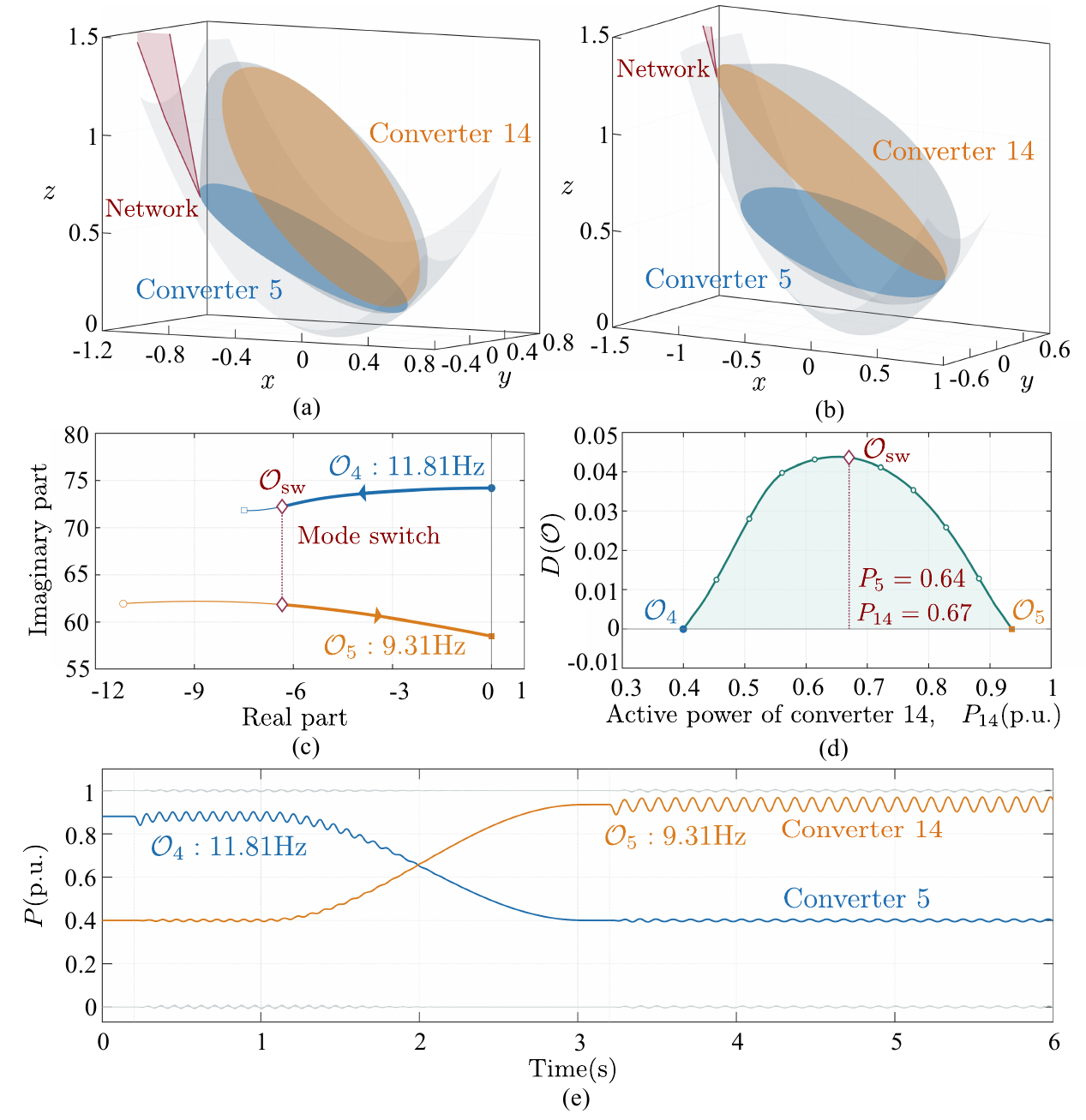}
\caption{Dominant-device switching under power redistribution.
(a), (b) DW shells at $\mathcal O_4$ and $\mathcal O_{5}$, evaluated at 12.89 and 9.25~Hz, respectively.
(c) DW shell separation margin. (d) Oscillatory pole trajectories. (e) Active-power responses.}
\label{fig:ieee68_switch}
\end{figure}

With the parameters in Appendix~\ref{app:ieee68} and
$\mathrm{gSCR}=2.10$, power redistribution can change which converter dominates the system response, and the dominant oscillatory mode may switch accordingly. For the boundary operating conditions in
Fig.~\ref{fig:ieee68_switch}(a) and~(b), the converter index
$i_\zeta$ in the limiting interaction record $\zeta$ switches from 5 to 14
as $(P_5,P_{14})$ varies from $(0.88,0.40)$~p.u. at $\mathcal O_4$
to $(0.40,0.94)$~p.u. at $\mathcal O_5$. The identified converters
dominate the 11.81~Hz and 9.31~Hz closed-loop modes, respectively.

The pole trajectories in Fig.~\ref{fig:ieee68_switch}(c) locate
the switch at $\mathcal O_{\mathrm{sw}}$, where the two modes have
equal real parts and $(P_5,P_{14})=(0.64,0.67)$~p.u. The positive
separation margin $D(\mathcal O_{\mathrm{sw}})=0.044$ in
Fig.~\ref{fig:ieee68_switch}(d) confirms that the switch occurs
inside the SCOR.
In Fig.~\ref{fig:ieee68_switch}(e), the perturbations specified in
Appendix~\ref{app:ieee68} reduce the active power reference by
$0.02$~p.u. for $0.06$~s, first at Converter~5 ($t=0.2$~s) and
then at Converter~14 ($t=3.2$~s). The 11.81~Hz oscillation excited
at $\mathcal O_4$ decays during redistribution from $t=1$~s to
$t=3$~s. At $\mathcal O_5$, the 9.31~Hz mode dominates the response
to the perturbation, consistent with the switch identified
from the interaction records. Thus the method uses the changes of interaction record $\zeta$ to identify dominant-converter switching during power redistribution.

\begin{figure}[!t]
\centering
\makeatletter
\def\@IEEEfigurecaptionsepspace{\vspace*{-0.1\baselineskip}}
\makeatother
\includegraphics[width=0.905\columnwidth]{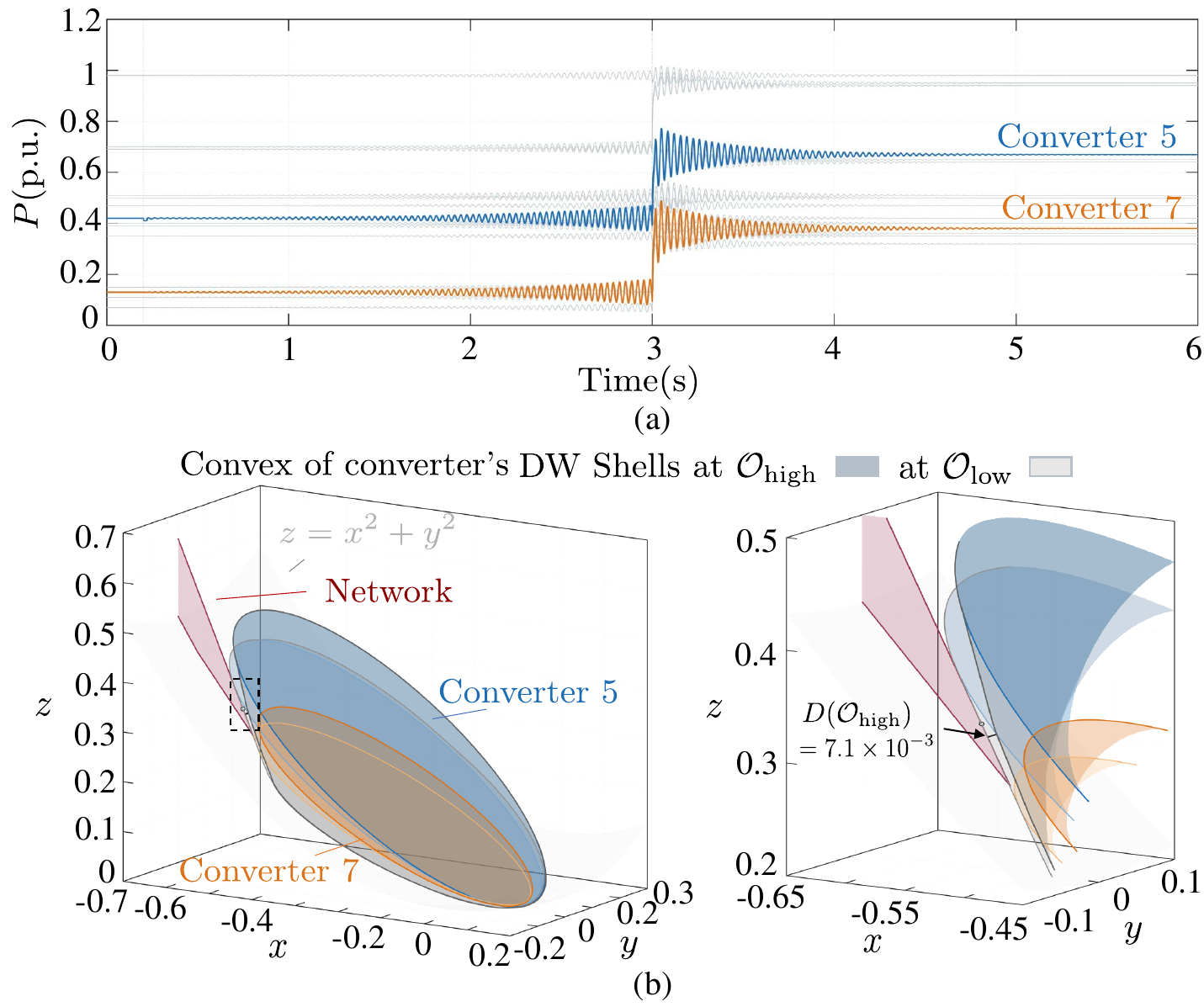}
\caption{Regional power increase in Area~A1.
(a) Active-power responses;
(b) DW shells and an enlarged view of their separation.}
\label{fig:ieee68_regional}
\end{figure}

\subsubsection{Counterintuitive Response to Regional Power Increase}
\label{sec:reginal poewr increase}
Let $\mathcal O_{\mathrm{low}}$ and $\mathcal O_{\mathrm{high}}$
denote the operating condition for the low- and high-output reference
settings in Table~\ref{tab:ieee68_regional_powers} of Appendix~\ref{app:ieee68}. In Fig.~\ref{fig:ieee68_regional}(a), the system
starts at $\mathcal O_{\mathrm{low}}$, At $t=0.20$~s, a 0.02s
perturbation reduces the active-power reference of Converter~5 by
$0.01$~p.u. The active-power oscillations of the system continue to grow. At $t=3$~s, the active-power references of
Converters~1-9 in Area~A1 each increase by $0.25$~p.u., with all
other parameters held fixed.
The oscillations then decay at
$\mathcal O_{\mathrm{high}}$. In Fig.~10(c) and (d), raising the
reference of Converter~14 alone amplified the oscillations.

Fig.~\ref{fig:ieee68_regional}(b) shows the DW shells at $f=31.91$~Hz and $\tau=1$.
At $\mathcal O_{\mathrm{low}}$, the convex hull of the converter
DW shells intersects the network DW shell with $\Phi^\star(\mathcal O_{\mathrm{low}})=-5.5\times10^{-3}<0$. 
At
$\mathcal O_{\mathrm{high}}$, the distance between them is
$D(\mathcal O_{\mathrm{high}})=\Phi^\star(\mathcal O_{\mathrm{high}})=7.1\times10^{-3}$.
Converters~5 and~7 jointly determine the limiting supporting
plane on the converter side.  This case shows that a higher regional output
can enhance the small-signal stability. 

\vspace{-0.45\baselineskip}
\section{Conclusion}
This paper develops a geometric method based on DW shell
separation to construct operating regions certified for small-signal
stability in PE-dominated power systems. The separation margin of DW shells determines the stability margin of the system and characterizes the underlying SCOR, where the critical converter--network interactions guide the
SCOR boundary search. By tracking these interactions, the method identifies
dominant device switching as operating conditions vary. Thanks to the geometric analysis enabled by DW shells, our method is scalable to heterogeneous multi-converter systems and is computationally much faster and more efficient than conventional methods based on eigenvalue computation.

\clearpage
\appendices
\section{Converter Admittance Model and Control Transfer Functions}
\label{app:converter_admittance}

\begin{samepage}
For converter \(i\), define
\(\alpha_{P,i}=P_i/V_i\) and \(\alpha_{Q,i}=Q_i/V_i\), where
\(V_i=V_{d0,i}\) and \(V_{q0,i}=0\). The local
\(dq\)-frame admittance is
\begin{equation}
\mathcal Y_{{\rm dq},i}(s;\mathcal{O}_i)
=
\begin{bmatrix}
Y_{11,i} & Y_{12,i} \\
Y_{21,i} & Y_{22,i}
\end{bmatrix}.
\label{eq:app_converter_admittance}
\end{equation}
\end{samepage}
The elements of $\mathcal Y_{{\rm dq},i}(s;\mathcal{O}_i)$ are constructed from
\[
Y_{11,i}
=
(G_{I,i}\mathrm{PI}_{P,i}\alpha_{P,i}+Y_{{\rm VF},i})/
(1+G_{I,i}\mathrm{PI}_{P,i}V_i),
\label{eq:app_y11}
\]
\[
Y_{12b,i}
=
(-G_{I,i}\mathrm{PI}_{P,i}\alpha_{Q,i})/
(1+G_{I,i}\mathrm{PI}_{P,i}V_i),
\label{eq:app_y12b}
\]
\[
Y_{21,i}
=
(-G_{I,i}\mathrm{PI}_{Q,i}\alpha_{Q,i})/
(1+G_{I,i}\mathrm{PI}_{Q,i}V_i),
\label{eq:app_y21}
\]
\[
Y_{22b,i}
=
(-G_{I,i}\mathrm{PI}_{Q,i}\alpha_{P,i}+Y_{{\rm VF},i})/
(1+G_{I,i}\mathrm{PI}_{Q,i}V_i).
\label{eq:app_y22b}
\]
The PLL contributions are included through
\[
Y_{12,i}
=
(Y_{12b,i}-f_{{\rm PLL},i}\alpha_{Q,i})/
(1+f_{{\rm PLL},i}V_i),
\]
\[
Y_{22,i}
=
(Y_{22b,i}-f_{{\rm PLL},i}\alpha_{P,i})/
(1+f_{{\rm PLL},i}V_i).
\]

The control and filter transfer functions are
\[
f_{{\rm VF},i}(s)
=
K_{{\rm VF},i}/(T_{{\rm VF},i}s+1),
\label{eq:app_fvf}
\]
\[
\mathrm{PI}_{{\rm CC},i}(s)
=
K_{{\rm CCP},i}+K_{{\rm CCI},i}/s,
\label{eq:app_picc}
\]
\[
\mathrm{PI}_{P,i}(s)
=
K_{{\rm PCP},i}+K_{{\rm PCI},i}/s,
\label{eq:app_pip}
\]
\[
\mathrm{PI}_{Q,i}(s)
=
K_{{\rm QCP},i}+K_{{\rm QCI},i}/s,
\label{eq:app_piq}
\]
\[
G_{I,i}(s)
=
\mathrm{PI}_{{\rm CC},i}(s)/
(sL_{F,i}/\omega_0+\mathrm{PI}_{{\rm CC},i}(s)),
\label{eq:app_gi}
\]
\[
Y_{{\rm VF},i}(s)
=
(1-f_{{\rm VF},i}(s))/
(sL_{F,i}/\omega_0+\mathrm{PI}_{{\rm CC},i}(s)),
\label{eq:app_yvf}
\]
\[
f_{{\rm PLL},i}(s)
=
(k_{p,{\rm PLL},i}+k_{i,{\rm PLL},i}/s)/s.
\label{eq:app_fpll}
\]

For the \(3\)-dB bandwidth of PLL 
\(\omega_{{\rm PLL}}^{\rm bw}\), the PLL gains are
\begin{equation}
k_{i,{\rm PLL}}
=
\left(\omega_{{\rm PLL}}^{\rm bw}\right)^2/(2+\sqrt{5}),
\quad
k_{p,{\rm PLL}}
=
\sqrt{2k_{i,{\rm PLL}}}.
\label{eq:app_pll_gains}
\end{equation}

\section{Geometry of Supporting Planes for DW Shell Separation}
\label{app:dw_supporting_planes}

This appendix relates the support values in~\eqref{eq:DW_support}
to the locations and spacing of the planes in Fig.~\ref{fig:bloch_parameterization_margin}(b).
Fix $n\in\mathbb S^2$ and let
$\Pi_n(t)=\{q\in\mathbb R^3:n^\top q=t\}$.
The scalar $n^\top q$ locates $q$ along $n$. Its minimum on
$\mathcal D_\tau$ and maximum on $\mathcal G$ give the respective
supporting planes,
\begin{equation}
\begin{aligned}
\Pi_{\mathcal D}
 &= \Pi_n\!\left(\min_{d\in\mathcal D_\tau} n^\top d\right)
  = \Pi_n\!\left(\alpha_{\mathcal D}^{-}(n;\tau)\right),\\
\Pi_{\mathcal G}
 &= \Pi_n\!\left(\max_{g\in\mathcal G} n^\top g\right)
  = \Pi_n\!\left(\alpha_{\mathcal G}^{+}(n)\right),
\end{aligned}
\end{equation}
where $d\in\mathcal D_\tau$ satisfy
$n^\top d\ge\alpha_{\mathcal D}^{-}(n;\tau)$, and all $g\in\mathcal G$
satisfy $n^\top g\le\alpha_{\mathcal G}^{+}(n)$. Each bound is
attained because the sets in (\ref{eq:DW_sets}) are compact.

The lower bound $\alpha_{\mathcal D}^{-}(n;\tau)$ and the upper bound
$\alpha_{\mathcal G}^{+}(n)$ give the value of $t$ for the two supporting planes of converte
and network DW shells, respectively. Since $\|n\|_2=1$, the line through
the origin parallel to $n$ crosses $\Pi_n(t)$ at $tn$. This line is
perpendicular to the supporting plane, so the distance from the origin to the
plane is $|t|$. For the two supporting planes, this gives
\begin{equation}
\begin{aligned}
\operatorname{proj}_{\Pi_{\mathcal D}}(0)
 &= \alpha_{\mathcal D}^{-}(n;\tau)n, &
\operatorname{dist}(0,\Pi_{\mathcal D})
 &= \lvert\alpha_{\mathcal D}^{-}(n;\tau)\rvert,\\
\operatorname{proj}_{\Pi_{\mathcal G}}(0)
 &= \alpha_{\mathcal G}^{+}(n)n, &
\operatorname{dist}(0,\Pi_{\mathcal G})
 &= \lvert\alpha_{\mathcal G}^{+}(n)\rvert.
\end{aligned}
\end{equation}

Both supporting planes cross the same line. Subtracting the network coordinate
$\alpha_{\mathcal G}^{+}(n)$ from the converter coordinate
$\alpha_{\mathcal D}^{-}(n;\tau)$ gives the directed gap in~\eqref{eq:directional_clearance},
measured along $n$ from the supporting plane of network to that of converters.
Its absolute value is the distance between the two supporting planes.
\begin{equation}
\begin{aligned}
\operatorname{proj}_{\Pi_{\mathcal D}}(0)
 -\operatorname{proj}_{\Pi_{\mathcal G}}(0)
 &= \Phi(n;\omega,\tau,\mathcal O)n,\\
\operatorname{dist}(\Pi_{\mathcal D},\Pi_{\mathcal G})
 &= \lvert\Phi(n;\omega,\tau,\mathcal O)\rvert.
\end{aligned}
\end{equation}

Under strict separation, Proposition~1 shows that the gap at the
maximizing normal $n^\star$ equals the shortest distance between
the converters' and network's DW shells.

\section{Computation of the Supporting Normal}
\label{app:dw_normal_search}

Fix $(\omega,\tau,\mathcal O)$ and a unit normal $n$. Suppose
converter $i$ and supporting vertex $p_r$ of the network DW shell uniquely attain the lower and
upper supports in~\eqref{eq:DW_support}, respectively. The network's
DW shell meets its supporting plane at $p_r$. By (\ref{eq:DW_sets}), the contact
point on the converter DW shell is found by minimizing
$n^\top T_\tau(c_i+\mathcal S_i b)$ over $\|b\|_2=1$.
For $\mathcal S_i^\top T_\tau n\ne0$, the minimizing vector $b_i$,
the contact point $d_i$, and the limiting  directed gap are
\begin{gather}
b_i=-\frac{\mathcal S_i^\top T_\tau n}
          {\|\mathcal S_i^\top T_\tau n\|_2},
\quad d_i=T_\tau(c_i+\mathcal S_i b_i),
\label{eq:dw_converter_contact}\\
\Phi(n;\omega,\tau,\mathcal O)=n^\top(d_i-p_r).
\label{eq:dw_contact_gap}
\end{gather}

Since the pair is unique at $n$, converter $i$ and the supporting vertex of network DW shell $r$ 
continue to determine the limiting directed gap for nearby normals. As the normal
rotates, the contact point $d_i$ can move on the converter DW shell. Since $\|b_i\|_2=1$, $b_i^\top\delta b_i=0$.
By~\eqref{eq:dw_converter_contact}, the displacement of $d_i$ along
the current normal is zero to first order:
\begin{equation}
\begin{aligned}
n^\top\delta d_i
 = (\mathcal S_i^\top T_\tau n)^\top\delta b_i
 = -\|\mathcal S_i^\top T_\tau n\|_2\,b_i^\top\delta b_i=0.
\end{aligned}
\label{eq:dw_contact_motion}
\end{equation}
Differentiating~\eqref{eq:dw_contact_gap} with $p_r$ fixed and
using~\eqref{eq:dw_contact_motion} gives
\begin{equation}
\begin{aligned}
\delta\Phi
 = (d_i-p_r)^\top\delta n+n^\top\delta d_i
 = (d_i-p_r)^\top\delta n.
\end{aligned}
\label{eq:dw_gap_variation}
\end{equation}
Since $n^\top\delta n=0$ for a rotation, only the component of
$d_i-p_r$ perpendicular to $n$ contributes to the change in the limiting directed gap.
The gradient on the unit sphere is therefore
\begin{equation}
g_{\mathbb S^2}(n)=(I_3-nn^\top)(d_i-p_r).
\label{eq:dw_contact_gradient}
\end{equation}
Substituting~\eqref{eq:dw_converter_contact}
into~\eqref{eq:dw_contact_gradient} gives~\eqref{eq:riemannian_gradient}.

At a trial normal $n^+$, the contact points can change. The previous
points still satisfy $d_i\in\mathcal D_\tau$ and $p_r\in\mathcal G$.
Hence (\ref{eq:directional_clearance}) gives
\begin{equation}
\begin{aligned}
\Phi(n^+;\omega,\tau,\mathcal O)
 &= \min_{d\in\mathcal D_\tau}(n^+)^\top d
    -\max_{g\in\mathcal G}(n^+)^\top g\\
 &\le (n^+)^\top(d_i-p_r).
\end{aligned}
\label{eq:dw_trial_gap_bound}
\end{equation}
The backtracking line search reevaluates both supports at $n^+$ because
the upper bound in~\eqref{eq:dw_trial_gap_bound} can increase even
when the actual directed gap decreases.

If several converter DW shells or supporting vertices of the network DW shell attain the same support values,
their contact points lie on the same supporting plane. If
$\mathcal S_i^\top T_\tau n=0$, all points on the weighted DW shell
of converter $i$ have the same projection along $n$. In either case,
or if the projected gradient is zero, the current normal can be
retained as a candidate. For the set $\mathcal N\subseteq\mathbb S^2$
of candidate normals,~\eqref{eq:DW_separation_margin} gives
\begin{equation}
\max_{n\in\mathcal N}\Phi(n;\omega,\tau,\mathcal O)
\le D(\omega,\tau,\mathcal O).
\label{eq:dw_candidate_gap_bound}
\end{equation}
A positive limiting directed gap certifies separation of the converter DW shell and
network DW shell at the specified $(\omega,\tau,\mathcal O)$.
If all candidate directed gaps are nonpositive, this lower bound leaves
separation unresolved.

\section{Numerical Evaluation of the Limiting Directed Gap
and Construction of the SCOR
}
\label{app:scor_numerical}

\subsection{Frequency Search for the Limiting Directed Gap}
\label{app:frequency search and local refinement}
The frequency search evaluates the limiting directed gap
$\Phi^\star(\mathcal O)$, which gives the DW shell separation margin
$D(\mathcal O)=\max\{0,\Phi^\star(\mathcal O)\}$.

At each admissible operating condition $\mathcal O$, the subroutine
uses the converter admittances and the Kron-reduced network model
obtained from the power-flow solution. At each angular frequency
$\omega$ on a coarse grid, it maximizes
$\Phi(n;\omega,\tau,\mathcal O)$ over $n\in\mathbb S^2$ for each
scaling parameter $\tau$, as described in Section~\ref{sec:decomposable_margin_evaluation}. The minimum
over $0<\tau\leq1$ gives the optimized limiting directed gap at $\omega$.

The search uses finer grids in frequency ranges with small
$D(\omega,\mathcal O)$. Within these ranges, frequencies are compared
by their limiting directed gaps, which can differ even when
$D(\omega,\mathcal O)=0$. The smallest directed gap found gives the
numerical estimate of $\Phi^\star(\mathcal O)$
in~\eqref{eq:overall_DW_margin}. A corresponding angular frequency
is denoted by $\omega^\star(\mathcal O)$.

\subsection{Interaction Selection and Local Predictor Evaluation}
\label{app:scor_predictor}
Appendix~\ref{app:frequency search and local refinement} gives the critical angular frequency $\omega^\star(\mathcal O)$
in~\eqref{eq:overall_DW_margin}. From the evaluated angular frequencies
$\mathcal F_\omega$, retain
\begin{equation}
  \mathcal F_{\mathrm{act}}(\mathcal O)
  =\left\{\omega\in\mathcal F_\omega:
    \frac{|\omega-\omega^\star(\mathcal O)|}{2\pi}
    \leq\Delta f_{\mathrm{ret}}\right\},
  \label{eq:scorapp-freq}
\end{equation}
where $\Delta f_{\mathrm{ret}}$ is the frequency tolerance in hertz.
Among the interactions identified at the maximizing normals, the local
predictor in~\eqref{eq:local predictor} uses
\begin{equation}
  \mathscr R(\mathcal O)=\{\zeta:\;
     \omega_\zeta\in\mathcal F_{\mathrm{act}}(\mathcal O),\quad
   m_\zeta(\mathcal O)\leq\Phi^\star(\mathcal O)+\epsilon_m\}
  \label{eq:scorapp-records}
\end{equation}
where $\epsilon_m$ is the tolerance for retaining interactions near the
limiting directed gap.

The vector $y$ contains the independent active and reactive power
setpoints, each normalized by the rated capacity $S_{B,i}$ of the
corresponding converter. For the $j$th coordinate, solve the power
flow at $y\pm\epsilon_{\mathrm{fd}}e_j$ to obtain
\begin{equation}
  \mathcal O_j^\pm=\mathcal O(y\pm\epsilon_{\mathrm{fd}}e_j),
  \label{eq:scorapp-perturb}
\end{equation}
where $e_j$ is the $j$th unit coordinate vector and
$\epsilon_{\mathrm{fd}}>0$ is the normalized perturbation. For converter~$i$, the corresponding power adjustment is
$\pm\epsilon_{\mathrm{fd}}S_{B,i}$. Hold $\zeta$ fixed at its value
for $\mathcal O$. If both perturbed operating conditions are
admissible, estimate the sensitivity by
\begin{equation}
  [q_{\zeta,y}]_j \approx
  \left[{m_\zeta(\mathcal O_j^+)-m_\zeta(\mathcal O_j^-)}\right]/
       {2\epsilon_{\mathrm{fd}}}.
  \label{eq:scorapp-fd}
\end{equation}
If only one perturbation is admissible, use a difference of one side
with $m_\zeta(\mathcal O)$. If neither is admissible, hold that
setpoint fixed during the current local search.

For $n_r$ retained interactions and $n_y$ independent power
coordinates used in the search, form the sensitivity matrix $Q_y$
and the search basis $U$ as
\begin{align}
  Q_y &=[\,q_{\zeta_1,y}\ \cdots\ q_{\zeta_{n_r},y}\,]
       \in\mathbb R^{n_y\times n_r}, \label{eq:scorapp-Q}\\
  U &=\operatorname{orth}\!\left([\,Q_y\ Q_{\mathrm{hist}}\,]\right),
       \label{eq:scorapp-U}
\end{align}
where the columns of $Q_{\mathrm{hist}}$ are the normalized directions of
previously accepted power adjustments. The columns of $U$ form an
orthonormal basis for the combined column space.

At $\mathcal O^{(k)}=\mathcal O(y)$, write the trial power adjustment
as $p_y=Uz$. Since $\lVert Uz\rVert_2=\lVert z\rVert_2$, the local
candidate region and the selected power adjustment are given by
\begin{equation}
  \begin{aligned}
  z^\star\in{}&\arg\min_z\ \widehat D_{\mathrm{loc}}(Uz)\\
  \text{subject to }&
    \lVert z\rVert_2\leq\delta_s,\quad
    \mathcal O(y+Uz)\in\mathbb O .
  \end{aligned}
  \label{eq:scorapp-opt}
\end{equation}
The selected adjustment is $p_y^\star=Uz^\star$, and its power-flow
solution is $\mathcal O^{(k+1)}=\mathcal O(y+p_y^\star)$.

\subsection{Boundary Refinement Tolerances}
\label{app:scor_seed}
During bisection in Algorithm~\ref{alg:scor_construction}, $y_L$ and
$y_R$ denote the normalized power setpoints at the two endpoints.
The bracket width shown in Fig.~\ref{fig:branch_guided_search}(b)
meets its tolerance when
\begin{equation}
  \lVert y_R-y_L\rVert_\infty\leq\epsilon_{\mathcal O}.
  \label{eq:scorapp-width}
\end{equation}
where $\epsilon_{\mathcal O}$ is the maximum allowable absolute
difference between corresponding normalized power setpoints at the two
endpoints. This tolerance measures the resolution of the boundary location.
Acceptance of a boundary operating condition requires admissibility
and the absolute tolerance $\epsilon_{\mathrm{bd}}$ on
$\Phi^\star(\mathcal O)$.

For the normal correction in~\eqref{eq:local tangent space}, at
most $N_\alpha$ trial values of $\alpha$ are evaluated for each
admissible $\mathcal O_c^\ell$. If none yields an admissible
$\mathcal O_b^+$ within the absolute gap tolerance $\epsilon_{\rm bd}$, the search continues
with the next tangent power adjustment.

\subsection{Tangent and Normal Power Adjustments along the SCOR Boundary}
\label{app:scor_tracing}
At $\mathcal O_b$, form $Q_y$ from $\mathscr R(\mathcal O_b)$
using~\eqref{eq:scorapp-fd} and~\eqref{eq:scorapp-Q}. For multiple
retained interactions, the weights used to estimate the boundary
normal are obtained from
\begin{equation}
  q_y=Q_yw^\star,\quad
  w^\star\in\arg\min_{w\in\mathcal W}\lVert Q_yw\rVert_2,
  \label{eq:scorapp-weights}
\end{equation}
where $\mathcal W=\{w\in\mathbb R^{n_r}:w\geq0,\,
\mathbf 1_{n_r}^{\top}w=1\}$. Thus $q_y$ is the minimum-norm convex
combination of the retained directed-gap sensitivities.

For $q_y\neq0$, construct a matrix $T_{\mathcal O_b}$ whose columns
form an orthonormal basis for the tangent space
$\mathcal T_{\mathcal O_b}(\nu_y)$ in~\eqref{eq:local tangent space}.
The basis and the $\ell$th tangent power adjustment satisfy
\begin{align}
  \nu_y^\top T_{\mathcal O_b}&=0,\quad
  T_{\mathcal O_b}^\top T_{\mathcal O_b}=I_{n_y-1},
      \label{eq:scorapp-tbasis}\\
  p_y^\ell&=\delta_s T_{\mathcal O_b}s^\ell,\quad
  \lVert s^\ell\rVert_2\leq1 .
      \label{eq:scorapp-tstep}
\end{align}
Here $s^\ell\in\mathbb R^{n_y-1}$ specifies the power adjustment in the local
tangent space. With $y$ evaluated at $\mathcal O_b$, the trial
power setpoints are $y_c=y+p_y^\ell$, and the corresponding
power-flow solution is $\mathcal O_c^\ell=\mathcal O(y_c)$.

\section{Three-Converter System Parameters}
\label{app:three_converter_parameters}

Table~\ref{tab:converter_control_parameters} lists the control parameters of converters in the three-converter case study.
Table~\ref{tab:three_converter_lines} gives the line parameters of
the three-converter system, and
Table~\ref{tab:three_converter_settings} specifies the numerical
settings used for SCOR construction.

\begin{table}[!h]
\caption{Converter and Control Parameters Used in the Three-Converter Case Study}
\label{tab:converter_control_parameters}
\centering
\footnotesize
\renewcommand{\arraystretch}{1.02}
\setlength{\tabcolsep}{3.5pt}
\begin{tabular}{c p{0.49\columnwidth} c}
\hline
Symbol & Description & Value \\
\hline
\(L_F\) & Filter inductance & \(0.05\) \\
\(K_{\rm VF}\) & Voltage feed-forward filter gain & \(1\) \\
\(T_{\rm VF}\) & Voltage feed-forward time constant & \(0.0075\) \\
\(K_{\rm CCP}\) & Current-controller proportional gain & \(0.3\) \\
\(K_{\rm CCI}\) & Current-controller integral gain & \(10\) \\
\(K_{\rm PCI},K_{\rm QCI}\) &
Active- and reactive-power controller integral gains & \(40\) \\
\hline
\(K_{\rm PCP},K_{\rm QCP}\) &
Active- and reactive-power controller proportional gains & \(0.8/0.5\) \\
\hline
\end{tabular}
\end{table}

\begin{table}[!h]
\caption{Line Parameters of the Three-Converter System}
\label{tab:three_converter_lines}
\centering
\footnotesize
\renewcommand{\arraystretch}{1.02}
\setlength{\tabcolsep}{4.0pt}
\begin{tabular}{cc|cc|cc}
\hline
Branch & \(X\) & Branch & \(X\) & Branch & \(X\) \\
\hline
\(1\text{--}4\) & \(0.238\) & \(2\text{--}8\) & \(0.171\) & \(4\text{--}5\) & \(0.076\) \\
\(4\text{--}9\) & \(0.048\) & \(7\text{--}8\) & \(0.076\) & \(3\text{--}6\) & \(0.333\) \\
\(8\text{--}9\) & \(0.048\) & \(6\text{--}7\) & \(0.047\) & \(9\text{--}10\) & \(0.037\) \\
\hline
\end{tabular}
\end{table}

\begin{table}[!h]
\centering
\caption{Numerical Settings in the Three-Converter Case Study}
\label{tab:three_converter_settings}
\footnotesize
\setlength{\tabcolsep}{2.5pt}
\renewcommand{\arraystretch}{1.05}

\begin{tabularx}{\columnwidth}{@{}
    >{\centering\arraybackslash}p{0.42\columnwidth}
    >{\centering\arraybackslash}p{0.15\columnwidth}
    >{\raggedright\arraybackslash}X@{}}
\hline
\textbf{Setting} & \textbf{Symbol} & \textbf{Value} \\
\hline

Frequency-search range
& $\omega/(2\pi)$
& $[0.01,100]$ Hz
\\

Frequency-retention window
& $\Delta f_{\rm ret}$
& $1.5$ Hz
\\

Interaction-record tolerance
& $\epsilon_m$
& $10^{-6}$
\\

Finite perturbation
& $\epsilon_{\rm fd}$
& $0.01$ in normalized coordinates
\\

Boundary tolerance
& $\epsilon_{\rm bd}$
& $10^{-6}$
\\

Active-power search range
& $P_i$
& $[0,1]$ p.u. for Fig.~8(b)
\\

Local search radius
& $\delta_s$
& $0.03$
\\

Normalized bracket-width tolerance
& $\epsilon_\mathcal{O}$
& $5\times10^{-5}$
\\

Maximum normal-correction evaluations
& $N_\alpha$
& $12$
\\

Number of $\mathcal O_b$ in Fig.~8
& $N_{\mathcal O_b}$
& $55000$
\\

Parallelization
& --
& disenabled
\\

\hline
\end{tabularx}
\end{table}

\FloatBarrier
\begingroup
\section{Modified IEEE 68-Bus System Parameters}
\label{app:ieee68}
The converters' power ratings are $S_1=\cdots=S_{13}=1$ and
$S_{14}=S_{15}=2$. All cases use $V_s=1\angle0$~p.u.,
and $Q_i=0$; converter and network parameters
remain fixed within each case.

\subsection{Network and Converter Parameters}
Table~\ref{tab:ieee68_lines} lists the 83 line parameters for
cases in Section~\ref{sec:dominant-converter switch} and Section~\ref{sec:reginal poewr increase},
with $R_{ij}=0.10X_{ij}$ and $\mathrm{gSCR}=2.23$.
For case in Section~\ref{sec:dominant-converter switch}, the line parameters are scaled
by 1.06, yielding $\mathrm{gSCR}=2.10$.

All converters have $L_F=0~{\rm p.u.}$, $R_F=1.00\times10^{-4}~{\rm p.u.}$,
$C_F=0.06~{\rm p.u.}$, $R_g=1.20\times10^{-2}~{\rm p.u.}$, and terminal shunt
capacitance $C_t=0.05~{\rm p.u.}$. The grid-side inductance is
$L_g=0.06~{\rm p.u.}$ for Converters~2--4 and $0.12~{\rm p.u.}$ for the others.

\begin{table}[!t]
\centering
\caption{Branch Reactances of the Modified IEEE 68-Bus System}\label{tab:ieee68_lines}
\scriptsize
\setlength{\tabcolsep}{3pt}\renewcommand{\arraystretch}{1.08}
\begin{tabular}{@{}cr|cr|cr|cr@{}}
\multicolumn{8}{r}{$X$: $\times10^{-3}$ p.u.} \\
\hline
Branch & $X$ & Branch & $X$ & Branch & $X$ & Branch & $X$ \\
\hline
1--54 & 151.3 & 21--68 & 3.600 & 36--61 & 2.613 & 52--55 & 3.547 \\
2--58 & 151.3 & 22--21 & 3.733 & 37--68 & 2.373 & 54--53 & 10.96 \\
3--62 & 151.3 & 23--22 & 185.9 & 38--31 & 3.920 & 55--54 & 4.027 \\
4--19 & 151.3 & 24--23 & 677.7 & 38--33 & 11.84 & 56--55 & 5.680 \\
5--20 & 151.3 & 24--68 & 1.573 & 40--41 & 22.40 & 57--56 & 3.413 \\
6--22 & 151.3 & 25--54 & 2.293 & 40--48 & 5.867 & 58--57 & 0.6933 \\
7--23 & 151.3 & 26--25 & 8.613 & 41--42 & 16.00 & 59--58 & 2.453 \\
8--25 & 151.3 & 27--37 & 4.613 & 42--18 & 16.00 & 60--57 & 2.987 \\
9--29 & 151.3 & 27--26 & 3.920 & 43--17 & 7.360 & 60--59 & 1.227 \\
10--31 & 151.3 & 28--26 & 12.64 & 44--39 & 10.96 & 61--60 & 9.680 \\
11--32 & 151.3 & 29--26 & 16.67 & 44--43 & 0.2933 & 63--58 & 2.187 \\
12--36 & 151.3 & 29--28 & 4.027 & 45--35 & 4.667 & 63--62 & 1.147 \\
13--17 & 151.3 & 30--53 & 1.973 & 45--39 & 22.37 & 63--64 & 11.60 \\
14--41 & 151.3 & 30--61 & 2.440 & 45--44 & 19.47 & 65--62 & 1.147 \\
15--42 & 151.3 & 31--30 & 4.987 & 46--38 & 7.573 & 65--64 & 11.60 \\
16--18 & 0.80 & 31--53 & 4.347 & 47--53 & 5.013 & 66--56 & 3.440 \\
17--36 & 1.200 & 32--30 & 7.680 & 48--47 & 3.573 & 66--65 & 2.693 \\
18--49 & 30.43 & 33--32 & 2.640 & 49--46 & 7.306 & 67--66 & 5.787 \\
18--50 & 7.680 & 34--33 & 4.187 & 51--45 & 2.800 & 68--67 & 2.507 \\
19--68 & 5.200 & 34--35 & 1.973 & 51--50 & 5.893 & 27--53 & 85.33 \\
20--19 & 146.5 & 36--34 & 2.960 & 52--37 & 2.187 &  &  \\
\hline
\end{tabular}

\end{table}

\subsection{Controller Parameters}
Tables~\ref{tab:ieee68_controls} and~\ref{tab:ieee68_pll}
list the controller parameters using the notation of
Appendix~\ref{app:converter_admittance}.
The controller gains of case in Section~\ref{sec:dominant-converter switch} match those of case in Section~\ref{sec:output patterns}, except that
$K_{{\rm PCI},5}=31.16$ and $T_{{\rm VF},14}=0.105~s$.
The PLL voltage filter has a time constant of 0.10~s.

\begin{table}[!b]
\centering
\caption{Controller Parameters for the Cases in Section~\ref{sec:output patterns} and Section~\ref{sec:reginal poewr increase}}\label{tab:ieee68_controls}
\footnotesize
\setlength{\tabcolsep}{2pt}\renewcommand{\arraystretch}{1.08}
\begin{tabular}{@{}crr@{\hspace{8pt}}crr@{}}
\hline
Parameter & Fig.~\ref{fig:ieee68_applicability} & Fig.~\ref{fig:ieee68_regional} & Parameter & Fig.~\ref{fig:ieee68_applicability} & Fig.~\ref{fig:ieee68_regional} \\
\hline
$K_{\rm CCP}$ & 0.3 & 0.23 & $K_{\rm QCP}$ & 1.5 & 0.42 \\
$K_{\rm CCI}$ & 10 & 7.73 & $K_{\rm QCI}$ & 150 & 41.78 \\
$K_{\rm PCP}$ & 0.5 & 1.84 & $K_{\rm VF}$ & 0.5 & 1.10 \\
$K_{\rm PCI}$ & 50 & 183.72 & $T_{\rm VF}$ (s) & 0.015 & $2.68\times10^{-3}$ \\
\hline
\end{tabular}

\end{table}

\begin{table}[!b]
\centering
\caption{PLL Bandwidths of Cases in Section~\ref{sec:68bus case} (rad/s)}\label{tab:ieee68_pll}
\footnotesize
\setlength{\tabcolsep}{0.7pt}\renewcommand{\arraystretch}{1.08}
\begin{tabular}{@{}crrr@{\hspace{4pt}}crrr@{\hspace{4pt}}crrr@{}}
\hline
$i$ & Fig.~\ref{fig:ieee68_applicability} & Fig.~\ref{fig:ieee68_switch} & Fig.~\ref{fig:ieee68_regional} & $i$ & Fig.~\ref{fig:ieee68_applicability} & Fig.~\ref{fig:ieee68_switch} & Fig.~\ref{fig:ieee68_regional} & $i$ & Fig.~\ref{fig:ieee68_applicability} & Fig.~\ref{fig:ieee68_switch} & Fig.~\ref{fig:ieee68_regional} \\
\hline
1 & 28.81 & 28.81 & 69.29 & 6 & 55.63 & 55.63 & 103.48 & 11 & 47.96 & 47.96 & 105.67 \\
2 & 28.81 & 28.81 & 68.64 & 7 & 32.64 & 32.64 & 38.20 & 12 & 55.63 & 55.63 & 87.57 \\
3 & 28.81 & 28.81 & 46.94 & 8 & 44.13 & 44.13 & 48.37 & 13 & 63.29 & 63.29 & 38.17 \\
4 & 28.81 & 28.81 & 63.43 & 9 & 55.63 & 55.63 & 68.31 & 14 & 53.33 & 47.98 & 20.16 \\
5 & 70.95 & 90.83 & 24.28 & 10 & 40.30 & 40.30 & 102.62 & 15 & 40.30 & 40.30 & 73.97 \\
\hline
\end{tabular}

\end{table}
Table~\ref{tab:ieee68_weights} lists the DW shell weights $W_i$ for each converter of the case in Section~IV-B1, and Table~\ref{tab:ieee68_other_weights} gives the DW shell weights for the cases in Sections~IV-B2 and~IV-B3.
\begin{table}[!t]
\centering
\caption{DW Shell Weights $W_i$ for the Case in Section~\ref{sec:output patterns}}\label{tab:ieee68_weights}
\footnotesize
\setlength{\tabcolsep}{1.3pt}\renewcommand{\arraystretch}{1.08}
\begin{tabular}{@{}crr@{\hspace{7pt}}crr@{\hspace{7pt}}crr@{\hspace{7pt}}crr@{\hspace{7pt}}crr@{}}
\hline
$i$ & $\mathcal O_1$ & $\mathcal O_3$ & $i$ & $\mathcal O_1$ & $\mathcal O_3$ & $i$ & $\mathcal O_1$ & $\mathcal O_3$ & $i$ & $\mathcal O_1$ & $\mathcal O_3$ & $i$ & $\mathcal O_1$ & $\mathcal O_3$ \\
\hline
1 & 0.63 & 0.78 & 4 & 0.67 & 0.66 & 7 & 0.94 & 0.82 & 10 & 0.60 & 0.69 & 13 & 0.95 & 0.68 \\
2 & 0.67 & 0.68 & 5 & 0.56 & 0.60 & 8 & 0.60 & 0.70 & 11 & 0.94 & 0.77 & 14 & 0.59 & 0.67 \\
3 & 0.95 & 0.74 & 6 & 0.58 & 0.73 & 9 & 0.94 & 0.72 & 12 & 0.94 & 0.64 & 15 & 0.57 & 0.61 \\
\hline
\end{tabular}

\end{table}

\begin{table}[!t]
\centering
\caption{DW Shell Weights $W_i$ for the Cases in Section~\ref{sec:dominant-converter switch} and Section~\ref{sec:reginal poewr increase}}\label{tab:ieee68_other_weights}
\footnotesize
\setlength{\tabcolsep}{1.3pt}\renewcommand{\arraystretch}{1.08}
\begin{tabular}{@{}crrr@{\hspace{7pt}}crrr@{\hspace{7pt}}crrr@{}}
\hline
$i$ & Fig.~\ref{fig:ieee68_regional} & $\mathcal O_4$ & $\mathcal O_5$ & $i$ & Fig.~\ref{fig:ieee68_regional} & $\mathcal O_4$ & $\mathcal O_5$ & $i$ & Fig.~\ref{fig:ieee68_regional} & $\mathcal O_4$ & $\mathcal O_5$ \\
\hline
1 & 0.23 & 0.40 & 0.52 & 6 & 0.19 & 0.35 & 0.45 & 11 & 0.19 & 0.54 & 0.74 \\
2 & 0.23 & 0.46 & 0.58 & 7 & 0.24 & 0.59 & 0.82 & 12 & 0.21 & 0.53 & 0.74 \\
3 & 0.25 & 0.62 & 0.82 & 8 & 0.24 & 0.37 & 0.47 & 13 & 0.24 & 0.53 & 0.73 \\
4 & 0.25 & 0.46 & 0.58 & 9 & 0.21 & 0.54 & 0.75 & 14 & 0.27 & 0.46 & 0.45 \\
5 & 0.28 & 0.32 & 0.54 & 10 & 0.19 & 0.38 & 0.48 & 15 & 0.21 & 0.37 & 0.45 \\
\hline
\end{tabular}

\end{table}
Tables~\ref{tab:ieee68_powers}-\ref{tab:ieee68_regional_powers} list the active power references (p.u.) for each converter at operating conditions $\mathcal O_1$-$\mathcal O_3$ in Section~\ref{sec:output patterns}, at $\mathcal O_4$ and $\mathcal O_5$ of case in Section~\ref{sec:dominant-converter switch}, and case in Section~\ref{sec:reginal poewr increase}, respectively.
\begin{table}[!t]
\centering
\caption{Active-Power References for the Cases in Section~\ref{sec:output patterns}(p.u.)}\label{tab:ieee68_powers}
\footnotesize
\setlength{\tabcolsep}{2pt}\renewcommand{\arraystretch}{1.08}
\begin{tabular}{@{}crrr@{\hspace{8pt}}crrr@{\hspace{8pt}}crrr@{}}
\hline
$i$ & $\mathcal O_1$ & $\mathcal O_2$ & $\mathcal O_3$ & $i$ & $\mathcal O_1$ & $\mathcal O_2$ & $\mathcal O_3$ & $i$ & $\mathcal O_1$ & $\mathcal O_2$ & $\mathcal O_3$ \\
\hline
1 & 1.00 & 0.94 & 0.69 & 6 & 1.00 & 0.99 & 0.71 & 11 & 0 & 0.06 & 0.66 \\
2 & 1.00 & 0.95 & 0.97 & 7 & 0 & 0.07 & 0.63 & 12 & 0 & 0.05 & 0.89 \\
3 & 0 & 0.03 & 0.86 & 8 & 1.00 & 0.98 & 0.77 & 13 & 0 & 0.02 & 0.83 \\
4 & 1.00 & 0.90 & 1.00 & 9 & 0 & 0.09 & 0.74 & 14 & 0.95 & 0.98 & 0.81 \\
5 & 1.00 & 1.00 & 0.91 & 10 & 1.00 & 0.93 & 0.80 & 15 & 1.00 & 0.97 & 0.94 \\
\hline
\end{tabular}

\end{table}

\begin{table}[!t]
\centering
\caption{Active-Power References for Dominant-Converter Switching (p.u.)}\label{tab:ieee68_switch_powers}
\footnotesize
\setlength{\tabcolsep}{1.3pt}\renewcommand{\arraystretch}{1.08}
\begin{tabular}{@{}crr@{\hspace{7pt}}crr@{\hspace{7pt}}crr@{\hspace{7pt}}crr@{\hspace{7pt}}crr@{}}
\hline
$i$ & $\mathcal O_4$ & $\mathcal O_5$ & $i$ & $\mathcal O_4$ & $\mathcal O_5$ & $i$ & $\mathcal O_4$ & $\mathcal O_5$ & $i$ & $\mathcal O_4$ & $\mathcal O_5$ & $i$ & $\mathcal O_4$ & $\mathcal O_5$ \\
\hline
1 & 1.00 & 1.00 & 4 & 1.00 & 1.00 & 7 & 0 & 0 & 10 & 1.00 & 1.00 & 13 & 0 & 0 \\
2 & 1.00 & 1.00 & 5 & 0.88 & 0.40 & 8 & 1.00 & 1.00 & 11 & 0 & 0 & 14 & 0.40 & 0.94 \\
3 & 0 & 0 & 6 & 1.00 & 1.00 & 9 & 0 & 0 & 12 & 0 & 0 & 15 & 1.00 & 1.00 \\
\hline
\end{tabular}

\end{table}
Table~\ref{tab:ieee68_checks} summarizes the DW shell separation margins $D(\mathcal O)$ and the real and imaginary parts of the rightmost system poles for the operating conditions examined in Section~\ref{sec:68bus case}.
\begin{table}[!t]
\centering
\caption{Active-Power References Before and After the Regional Power Increase (p.u.)}\label{tab:ieee68_regional_powers}
\footnotesize
\setlength{\tabcolsep}{2pt}\renewcommand{\arraystretch}{1.08}
\begin{tabular}{@{}crr@{\hspace{8pt}}crr@{\hspace{8pt}}crr@{}}
\hline
$i$ & Before & After & $i$ & Before & After & $i$ & Before & After \\
\hline
1 & 0.70 & 0.95 & 6 & 0.39 & 0.64 & 11 & 0.42 & 0.42 \\
2 & 0.07 & 0.32 & 7 & 0.13 & 0.38 & 12 & 0.98 & 0.98 \\
3 & 0.69 & 0.94 & 8 & 0.40 & 0.65 & 13 & 0.35 & 0.35 \\
4 & 0.15 & 0.40 & 9 & 0.11 & 0.36 & 14 & 0.51 & 0.51 \\
5 & 0.42 & 0.67 & 10 & 0.47 & 0.47 & 15 & 0.50 & 0.50 \\
\hline
\end{tabular}

\end{table}

For the boundary conditions in Fig.~\ref{fig:ieee68_applicability}(c)
and~(d), a perturbation
along the phase of PLL is applied at 0.20~s for 0.02~s. 
At 1~s, the active power reference of converter~14 increases to 1.00 and 0.90~p.u. for
$\mathcal O_1$ and $\mathcal O_3$, respectively. Active power references of converter~14
decrease to 0.60~p.u. at 3~s and the remaining active power references of other converters are fixed.

During the transition from $\mathcal O_4$ to $\mathcal O_5$ in
Fig.~\ref{fig:ieee68_switch}(a), the active power references follow
$P^{\rm ref}(t)=(1-\theta(t))P(\mathcal O_4)+\theta(t)P(\mathcal O_5)$,
where $\theta=0$ for $t\leq1$~s,
$\theta=\{1-\cos[\pi(t-1)/2]\}/2$ for $1<t<3$~s,
and $\theta=1$ thereafter.
A reference pulse $-0.06\sin^2[\pi(t-t_0)/0.06]$~p.u.
is applied over $[t_0,t_0+0.06]$~s to Converter~5 at
$t_0=0.20$~s and Converter~14 at $t_0=3.20$~s.

\begin{table}[!htbp]
\centering
\caption{DW Shell Separation Margins and Rightmost System Poles for the Cases in Section~\ref{sec:68bus case}}\label{tab:ieee68_checks}
\footnotesize
\setlength{\tabcolsep}{3pt}\renewcommand{\arraystretch}{1.08}
\begin{tabular}{@{}lrrr@{}}
\hline
Operating point & $D(\mathcal O)$ & $\Re\lambda$ & $\Im\lambda$ \\
\hline
\multicolumn{4}{c}{Boundary cases (Fig.~\ref{fig:ieee68_applicability})} \\
$\mathcal O_1$ & $\approx0$ & $\approx0$ & 72 \\
$\mathcal O_1$, $P_{14}=1.00$ & --- & 0.49 & 72 \\
$\mathcal O_1$, $P_{14}=0.60$ & --- & $-1.4$ & 74 \\
$\mathcal O_3$ & $\approx0$ & $\approx0$ & 72 \\
$\mathcal O_3$, $P_{14}=0.90$ & --- & 0.49 & 72 \\
$\mathcal O_3$, $P_{14}=0.60$ & --- & $-0.64$ & 73 \\
\hline\multicolumn{4}{c}{Dominant-device switching (Fig.~\ref{fig:ieee68_switch})} \\
$\mathcal O_4$ & $\approx0$ & $\approx0$ & 74 \\
$\mathcal O_5$ & $\approx0$ & $\approx0$ & 58 \\
\hline\multicolumn{4}{c}{Regional power increase (Fig.~\ref{fig:ieee68_regional})} \\
Before & $-5.5\times10^{-3}$ & 1.3 & 190 \\
After & $7.1\times10^{-3}$ & $-2.2$ & 180 \\
\hline
\end{tabular}
\end{table}

\FloatBarrier
\endgroup

\begin{thebibliography}{99}

\bibitem{kravis2024inverter}
R.~Kravis, G.~E. Colon-Reyes, and D.~S. Callaway,
``Small-signal stability in inverter-dominated grids: Exploring the
role of gains, line dynamics, and operating conditions,'' in
\emph{Proc. IEEE Power Energy Soc. Gen. Meeting}, 2024, pp.~1--5.

\bibitem{shah2019largesignal}
S.~Shah, P.~Koralewicz, V.~Gevorgian, R.~Wallen, K.~Jha, D.~Mashtare,
R.~Burra, and L.~Parsa, ``Large-signal impedance-based modeling and
mitigation of resonance of converter-grid systems,'' \emph{IEEE Trans.
Sustain. Energy}, vol.~10, no.~3, pp.~1439--1449, Jul. 2019.

\bibitem{zou2020twovar}
X.~Zou, X.~Du, and H.-M. Tai, ``Two-variable admittance model for
D-PMSG-based wind turbine and stability criterion based on magnitude
and phase contour plot,'' \emph{IEEE Trans. Power Electron.}, vol.~35,
no.~2, pp.~1484--1498, Feb. 2020.

\bibitem{zhang2021annimpedance}
M.~Zhang, X.~Wang, D.~Yang, and M.~G. Christensen, ``Artificial neural
network based identification of multi-operating-point impedance model,''
\emph{IEEE Trans. Power Electron.}, vol.~36, no.~2, pp.~1231--1235,
Feb. 2021.

\bibitem{qiu2022blackbox}
Q.~Qiu, Y.~Huang, R.~Ma, J.~Kurths, and M.~Zhan, ``Black-box impedance
prediction of grid-tied VSCs under variable operating conditions,''
\emph{IEEE Access}, vol.~10, pp.~1289--1303, 2022.

\bibitem{gong2019synchronization}
H.~Gong, D.~Yang, and X.~Wang, ``Impact analysis and mitigation of
synchronization dynamics for DQ impedance measurement,'' \emph{IEEE
Trans. Power Electron.}, vol.~34, no.~9, pp.~8797--8807, Sep. 2019.

\bibitem{liu2023vopim}
W.~Liu, X.~Xie, J.~Shair, and J.~Zhang, ``Stability region analysis of
grid-tied voltage sourced converters using variable operating point
impedance model,'' \emph{IEEE Trans. Power Syst.}, vol.~38, no.~2,
pp.~1125--1137, Mar. 2023.

\bibitem{zhang2024dnn}
M.~Zhang and Q.~Xu, ``Deep neural network-based stability region
estimation for grid-converter interaction systems,'' \emph{IEEE Trans.
Ind. Electron.}, vol.~71, no.~10, pp.~12233--12243, Oct. 2024.

\bibitem{molzahn2017opfspaces}
D.~K. Molzahn, ``Computing the feasible spaces of optimal power flow
problems,'' \emph{IEEE Trans. Power Syst.}, vol.~32, no.~6,
pp.~4752--4763, Nov. 2017.

\bibitem{nguyen2019inner}
H.~D. Nguyen, K.~Dvijotham, and K.~Turitsyn, ``Constructing convex
inner approximations of steady-state security regions,'' \emph{IEEE
Trans. Power Syst.}, vol.~34, no.~1, pp.~257--267, Jan. 2019.

\bibitem{lee2020feasiblepath}
D.~Lee, K.~Turitsyn, D.~K. Molzahn, and L.~A. Roald, ``Feasible path
identification in optimal power flow with sequential convex
restriction,'' \emph{IEEE Trans. Power Syst.}, vol.~35, no.~5,
pp.~3648--3659, Sep. 2020.

\bibitem{zeng2002pdsr}
Y.~Zeng and Y.~Yu, ``A practical direct method for determining
dynamic security regions of electrical power systems,'' in
\emph{Proc. Int. Conf. Power System Technology (PowerCon)}, 2002,
vol.~2, pp.~1270--1274.

\bibitem{xue2006dsr}
A.~Xue, F.~F. Wu, Q.~Lu, and S.~Mei, ``Power system dynamic
security region and its approximations,'' \emph{IEEE Trans. Circuits
Syst. I, Reg. Papers}, vol.~53, no.~12, pp.~2849--2859, Dec. 2006.

\bibitem{makarov2009widearea}
Y.~V. Makarov, P.~Du, S.~Lu, T.~B. Nguyen, J.~Burns, and
J.~Gronquist, ``Wide-area dynamic security region,'' in
\emph{Proc. IEEE 41st North Amer. Power Symp.}, 2009, pp.~1--6.

\bibitem{lee2015sor}
D.~Lee, P.~Srikantha, and D.~Kundur, ``Secure operating region
simplification in dynamic security assessment,'' in \emph{Proc. IEEE
Int. Conf. Smart Grid Commun. (SmartGridComm)}, 2015, pp.~79--84.

\bibitem{ren2025pdsr}
J.~Ren, Y.~Zeng, and C.~Qin, ``Practical dynamic security region
model: A hybrid physical model-driven and data-driven approach,''
\emph{IEEE Trans. Power Syst.}, vol.~40, no.~1, pp.~728--739,
Jan. 2025.

\bibitem{qin2013sssr}
C.~Qin and Y.~Yu, ``Small signal stability region of power systems
with DFIG in injection space,'' \emph{J. Mod. Power Syst. Clean
Energy}, vol.~1, no.~2, pp.~127--133, Sep. 2013.

\bibitem{du2023allspeed}
C.~Du, X.~Du, C.~Tong, Y.~Li, and P.~Zhou, ``Stability analysis for
DFIG-based wind farm grid-connected system under all wind speed
conditions,'' \emph{IEEE Trans. Ind. Appl.}, vol.~59, no.~2,
pp.~2430--2444, Mar./Apr. 2023.

\bibitem{xie2025sor}
W.~Xie, F.~Xiao, Y.~Zheng, G.~Kuang, C.~Tu, L.~Long, and Q.~Guo,
``Analysis of the safe operation region of grid-connected converters
under time-varying operating point conditions,'' \emph{Int. J. Electr.
Power Energy Syst.}, vol.~169, Art. no.~110739, 2025.

\bibitem{xie2023fullspace}
W.~Xie, F.~Xiao, C.~Tu, Y.~Zheng, Z.~Xiao, and Q.~Guo,
``Full-operating-space based stability analysis of grid-connected
inverter considering the time-varying characteristic of operating
point,'' in \emph{Proc. 6th Int. Conf. Energy, Electrical and Power
Engineering (CEEPE)}, 2023, pp.~781--787.

\bibitem{wang2024sssr}
J.~Wang, H.~Zhao, and P.~Wang, ``Stability analysis of grid-connected
inverter under full operating conditions based on small-signal
stability region,'' \emph{Sustain. Energy, Grids Netw.}, vol.~40,
Art. no.~101515, 2024.

\bibitem{liu2024goscr}
C.~Liu, H.~Xin, D.~Wu, H.~Gao, H.~Yuan, and Y.~Zhou, ``Generalized
operational short-circuit ratio for grid strength assessment in power
systems with high renewable penetration,'' \emph{IEEE Trans. Power
Syst.}, vol.~39, no.~4, pp.~5479--5494, Jul. 2024.

\bibitem{zhan2024injection}
Y.~Zhan, X.~Xie, X.~Wang, P.~Zi, and L.~Wang, ``Injection-space
security region for sub/super-synchronous oscillation in wind power
integrated power systems,'' \emph{IEEE Trans. Power Syst.}, vol.~39,
no.~2, pp.~3912--3920, Mar. 2024.

\bibitem{liu2016pvprob}
S.~Liu, P.~X. Liu, and X.~Wang, ``Stability analysis of
grid-interfacing inverter control in distribution systems with
multiple photovoltaic-based distributed generators,'' \emph{IEEE Trans.
Ind. Electron.}, vol.~63, no.~12, pp.~7339--7348, Dec. 2016.

\bibitem{xiao2026tgmm}
R.~Xiao, C.~Wan, Z.~He, and P.~Ju, ``Probabilistic small-signal
stability analysis of power systems with renewable energy: A truncated
GMM-based analytical method,'' \emph{IEEE Trans. Power Syst.},
vol.~41, no.~2, pp.~1294--1307, Mar. 2026.

\bibitem{benedetti2026pssa}
L.~I. Benedetti, A.~Egea-\`Alvarez, R.~Preece, and P.~N. Papadopoulos,
``Enabling characterisation of dynamic interactions with probabilistic
small-signal analysis in converter-integrated power systems,''
\emph{IEEE Trans. Power Syst.}, vol.~41, no.~2, pp.~942--954,
Mar. 2026.

\bibitem{liu2025vulnerable}
Z.~Liu, Y.~Chen, Z.~Zhang, J.~Ma, and T.~Huang, ``Identification of
vulnerable nodes and sensitivity analysis of control parameters for
multiple grid-connected converter systems,'' \emph{IEEE Trans. Sustain.
Energy}, vol.~16, no.~3, pp.~1602--1612, Jul. 2025.

\bibitem{wang2020phases}
D.~Wang, W.~Chen, S.~Z. Khong, and L.~Qiu, ``On the phases of a complex
matrix,'' \emph{Linear Algebra Appl.}, vol.~593, pp.~152--179, May 2020.

\bibitem{huang2024gainphase}
L.~Huang, D.~Wang, X.~Wang, H.~Xin, P.~Ju, K.~H. Johansson, and
F.~D\"orfler, ``Gain and phase: Decentralized stability conditions for
power electronics-dominated power systems,'' \emph{IEEE Trans. Power
Syst.}, vol.~39, no.~6, pp.~7240--7256, Nov. 2024.

\bibitem{baron2025mixed}
E.~Baron-Prada, A.~Anta, A.~Padoan, and F.~D\"orfler, ``Mixed small gain
and phase theorem: A new view using scale relative graphs,'' in
\emph{Proc. Eur. Control Conf. (ECC)}, 2025, pp.~114--119.

\bibitem{baron2025decentralized}
E.~Baron-Prada, A.~Anta, and F.~D\"orfler, ``On decentralized stability
conditions using scaled relative graphs,'' \emph{IEEE Control Syst.
Lett.}, vol.~9, pp.~691--696, 2025.

\bibitem{baron2027impact}
E.~Baron-Prada, A.~Anta, and F.~D\"orfler, ``On the impact of operating
points on small-signal stability: Decentralized stability sets via scaled
relative graphs,'' \emph{Electric Power Systems Research}, vol.~262,
Art. no.~113570, 2027.

\bibitem{huang2025projecting}
L.~Huang, L.~Luo, R.~Leng, H.~Xin, D.~Wang, and F.~D\"orfler,
``Geometric decentralized stability certificate for power systems based
on projecting DW shells,'' arXiv:2508.17033v3, 2025.

\bibitem{zhang2025phantom}
D.~Zhang, X.~Yang, A.~Ringh, and L.~Qiu, ``The phantom of
Davis--Wielandt shell: A unified framework for graphical stability
analysis of MIMO LTI systems,'' arXiv:2507.19918, 2025.

\bibitem{Kimura2003}
G. Kimura, ``The Bloch vector for $N$-level systems,''
\emph{Phys. Lett. A}, vol. 314, nos. 5--6,
pp. 339--349, Aug. 2003.

\bibitem{boumal2023intromanifolds}
N. Boumal, \emph{An Introduction to Optimization on Smooth Manifolds}.
Cambridge, U.K.: Cambridge University Press, 2023.

\bibitem{dong2019gscr}
W.~Dong, H.~Xin, D.~Wu, and L.~Huang, ``Small signal
stability analysis of multi-infeed power electronic systems based on grid
strength assessment,'' \emph{IEEE Trans. Power Syst.}, vol.~34, no.~2,
pp.~1393--1403, Mar. 2019.
\end{thebibliography}
\end{document}